\RequirePackage{fix-cm}
\documentclass[10pt,a4paper]{article}

\usepackage[left=2.1cm,right=2.1cm,top=2.15cm,bottom=2.2cm,headheight=22pt]{geometry}
\usepackage[utf8]{inputenc}
\usepackage[T1]{fontenc}
\usepackage{tgtermes}
\usepackage[scaled=0.91]{helvet}

\usepackage{amsmath,amssymb}
\usepackage{graphicx}
\usepackage{booktabs}
\usepackage{array}
\usepackage[dvipsnames,table]{xcolor}
\usepackage{microtype}
\usepackage{titlesec}
\usepackage{fancyhdr}
\usepackage{caption}
\usepackage[numbers,super,sort&compress]{natbib}
\usepackage[colorlinks=true,linkcolor=nanavy,citecolor=nanavy,urlcolor=nanavy]{hyperref}

\definecolor{naburgundy}{HTML}{7A1C38}
\definecolor{nanavy}{HTML}{163A59}
\definecolor{naslate}{HTML}{4A5562}
\definecolor{narule}{HTML}{CFD7DF}
\definecolor{nahighlight}{HTML}{F2F6FA}
\definecolor{naabstractbar}{HTML}{163A59}

\renewcommand{\headrulewidth}{0.4pt}
\renewcommand{\headrule}{\hbox to\headwidth{\color{narule}\leaders\hrule height \headrulewidth\hfill}}

\titleformat{\section}{\sffamily\fontsize{13}{15}\selectfont\bfseries\color{nanavy}}{}{0pt}{}
\titlespacing*{\section}{0pt}{14pt}{6pt}
\titleformat{\subsection}{\sffamily\fontsize{10.8}{13}\selectfont\bfseries\color{nanavy}}{}{0pt}{}
\titlespacing*{\subsection}{0pt}{11pt}{3.5pt}

\DeclareCaptionLabelSeparator{napipe}{\,\textbf{|}\,}
\renewcommand{\figurename}{Fig.}

\newcommand{\msun}{M_{\odot}}
\newcommand{\teff}{T_{\mathrm{eff}}}
\newcommand{\logg}{\log g}
\newcommand{\feh}{\mathrm{[Fe/H]}}
\newcommand{\mh}{\mathrm{[M/H]}}
\newcommand{\numax}{\nu_{\max}}
\newcommand{\fastro}{f_{\mathrm{astro}}}
\newcommand{\mwd}{M_{\mathrm{WD}}}
\newcommand{\mseis}{M_{1,\mathrm{seis}}}
\newcommand{\mwdseis}{M_{\mathrm{WD,seis}}}
\newcommand{\cnred}{\mathrm{CN}_{\mathrm{red}}}
\newcommand{\bn}{\mathrm{BN}_{415}}

\renewcommand{\topfraction}{0.68}
\renewcommand{\textfraction}{0.22}

\begin{document}
\thispagestyle{empty}

{\color{naburgundy}\hrule height 1.6pt}
\vspace{6pt}
\noindent{\sffamily\fontsize{7.5}{9}\selectfont\bfseries\color{naburgundy}RESEARCH ARTICLE MANUSCRIPT\quad\color{narule}|\quad\color{naslate}PREPARED FOR \textit{NATURE ASTRONOMY}\hfill\normalfont 2026 December 6}
\vspace{11pt}

\noindent{\sffamily\fontsize{16.5}{20.5}\selectfont\bfseries\color{black}%
Low-mass recipients, not massive white dwarfs,\\[1pt]
drive disk extrinsic carbon stars\par}
\vspace{9pt}

\noindent{\sffamily\fontsize{9.5}{12.5}\selectfont\textbf{Yuyang Li}$^{1,2}$ and \textbf{Cunshi Wang}$^{1,2,\star}$}\\[3pt]
{\sffamily\fontsize{8.2}{11}\selectfont\color{naslate}%
$^{1}$National Astronomical Observatories, Chinese Academy of Sciences, Beijing 100101, China\\
$^{2}$School of Astronomy and Space Science, University of Chinese Academy of Sciences, Beijing 100049, China\\
$^{\star}$Corresponding author: \href{mailto:wangcunshi@nao.cas.cn}{wangcunshi@nao.cas.cn}}
\vspace{9pt}
{\color{narule}\hrule height 0.5pt}
\vspace{9pt}

\noindent\begin{tabular}{!{\color{naabstractbar}\vrule width 2pt}p{\dimexpr\textwidth-14pt\relax}}
{\sffamily\fontsize{8.5}{10}\selectfont\bfseries\color{nanavy}Abstract}\\[3pt]
{\fontsize{9.6}{12.4}\selectfont\noindent
Open-cluster white dwarfs exhibit a non-monotonic initial--final mass relation peaking at $0.70$--$0.75\,\msun$, linked to prolonged core growth during carbon-star evolution. Extrinsic barium and CH red giants---polluted by former asymptotic-giant-branch companions now cooled into white dwarfs---provide a direct binary test of this paradigm. By inverting molecular-blanketing erasure in \textit{Gaia} DR4, we assemble 3,101 candidate polluted binaries and spectrally isolate 120 carbon-rich CH giants with $\mathrm{C/O}>1$ alongside 467 oxygen-rich barium giants with three-dimensional orbits. Across the Galactic thin disk, thick disk and halo, CH binaries occupy more circular orbits and show 37--45\% larger astrometric mass functions, mimicking a $0.72\,\msun$ thin-disk white-dwarf peak under shared oxygen-rich primary-mass priors. Direct multi-sector TESS asteroseismology of 22 CH and 45 barium giants resolves this degeneracy: disk CH primaries are $0.41\,\msun$ lighter, $1.09$ versus $1.51\,\msun$, confirmed by interior frequency separations and Galactic vertical excursions. Accounting for this envelope-dilution selection eliminates any detectable disk white-dwarf excess, $0.588$ versus $0.595\,\msun$, leaves a suggestive $+0.049\,\msun$ halo excess, and shows how uncalibrated chemical-class priors can fabricate compact-remnant peaks in \textit{Gaia} DR4.
}
\end{tabular}
\vspace{10pt}

During the thermally pulsing asymptotic giant branch (TP-AGB) phase, recurrent third dredge-up mixes freshly synthesized $^{12}\mathrm{C}$ and slow neutron-capture ($s$-process) elements into the stellar envelope\cite{Cristallo2015,KarakasLugaro2016}. Once surface carbon exceeds natal oxygen ($\mathrm{C/O}>1$), atmospheric opacity shifts from metal oxides to carbon-bearing molecules ($\mathrm{C}_2$ and CN) and amorphous carbon dust, altering wind mass loss and core growth\cite{Marigo2020,Addari2024}. White dwarfs in Milky Way open clusters reveal an upward kink in the initial--final mass relation (IFMR) peaking near $0.70$--$0.75\,\msun$ across progenitor masses $1.65 \lesssim M_i/\msun \lesssim 2.10$, interpreted as prolonged core growth during carbon-star formation\cite{Cummings2018,Marigo2020,Addari2024,Miller2025,Miller2026}. Wider-field and binary samples give mixed results, with evidence that interaction can truncate AGB core growth\cite{Cunningham2024,Hollands2024,Shahaf2024,Shahaf2025,Ironi2025,Shi2026}. Meanwhile, post-accretion models and recent asteroseismology emphasize that forming an extrinsic carbon-rich star depends strongly on the recipient's own convective-envelope mass and natal oxygen budget\cite{Dimoff2025,Sarmah2026}.

Extrinsic barium (Ba) and CH red giants provide a fossil laboratory for testing these competing evolutionary pathways. Each system is the surviving secondary of a wide post-mass-transfer binary whose initially more massive AGB companion polluted its envelope before cooling into an optically faint white dwarf\cite{McClureWoodsworth1990,Jorissen2019,EscorzaDeRosa2023}. Classical Ba giants remain oxygen-rich ($\mathrm{C/O}<1$)\cite{Roriz2025}, whereas CH giants display deep $\mathrm{C}_2$ Swan absorption at 474, 516 and 563\,nm marking $\mathrm{C/O}>1$ envelopes\cite{Jorissen2016}. Fewer than 30 CH binaries had measured orbits before \textit{Gaia} Data Release 4 (DR4), and none had direct asteroseismic primary masses, leaving the $M_1$--$\mwd$ degeneracy unresolved\cite{McClureWoodsworth1990,Jorissen2016,Jorissen2019}.

\subsection*{Reversing pipeline blanketing unlocks a verified carbon-star binary census}

Automated spectroscopic pipelines systematically erase the most heavily CN- and $\mathrm{C}_2$-blanketed giants whenever molecular absorption departs from standard oxygen-rich training grids (Extended Data Fig.~\ref{fig:ed_erasure}b and Methods). In GALAH, transitioning from radiative-transfer synthesis in DR3 to neural-network emulation in DR4\cite{Buder2025} causes 220 of 676 strong-Ba cool giants ($\mathrm{[Ba/Fe]}_{\mathrm{DR3}} > +1.00$, 32.5\%) to drop below $+0.30$\,dex or disappear, including 128 unflagged silent drops, alongside a sample ceiling at $\mathrm{[Ba/Fe]}_{\mathrm{DR4}} = +1.438$\,dex. Similarly, \textit{Gaia} DR4 \texttt{ApChem} omits joint raw and calibrated cerium for 81 of 86 APOGEE-confirmed $\mathrm{[Ce/Fe]} > +0.50$ giants (94.2\%), and APOGEE DR17 masks cerium in 25.9\% of our catalog matches. Whereas GALAH DR3 radiative-transfer searches recovered nearly 3,000 Ba-rich stars\cite{Levine2026}, recent GALAH DR4 neural-network searches miss the most heavily polluted systems\cite{Escorza2026,Yang2026}, paralleling the carbon-blanketing reddening that shifts carbon-rich dwarfs out of astrometric white-dwarf selections\cite{Yamaguchi2026a}.

We inverted these blanketing distortions into an all-sky detector across 77,710 core cool giant plus dark-companion binaries in \textit{Gaia} DR4\cite{GaiaDR42026}. Pairing depressed \texttt{GSP-Spec} $[\alpha/\mathrm{Fe}]_{\mathrm{spec}}$ or severe molecular-mismatch broadening flags (\texttt{flag999}) with blanketing-inflated \texttt{GSP-Phot} pseudo-metallicity---and excluding photometrically variable sources---yields 3,101 candidate Ba/CH+WD binaries, including 2,627 full three-dimensional \texttt{AstroSpectroSB1} orbits (Supplementary Data~1 and Methods). Among the 159 catalog stars with published high-resolution GALAH DR3 or APOGEE Ba/Ce abundances, 149 (93.7\%) exceed our $s$-process enrichment thresholds. DR4 variability, emission and multiplicity tables yield no eclipsing, ellipsoidal, rotation-modulated, emission-line or symbiotic contaminants; 2,382 stars are \texttt{NON\_VARIABLE}. Compared with 57,431 chemically normal dark-companion giants from the same DR4 pool, the 3,101-star catalog shows pronounced all-sky circularization: median eccentricity drops from $0.244$ to $0.110$ (Mann--Whitney $p < 10^{-300}$; Extended Data Fig.~\ref{fig:ed_erasure}a).

We externally flux-calibrated 1,252 DR4 BP/RP (XP) spectra (Methods) to separate carbon-rich CH giants from oxygen-rich CN-strong Ba giants. Fixed rectified indices of the 474 and 516\,nm $\mathrm{C}_2$ Swan bands, the violet Bond--Neff depression $\bn$ and red CN absorption $\cnred$ isolate 120 non-LPV \texttt{AstroSpectroSB1} $\mathrm{C}_2$-CH giants from 467 CN-Ba and 275 weak-CN giants. Against DR4's independent long-period variable (LPV) chemical taxonomy\cite{Mowlavi2026}, this classifier achieves 87.5\% recall on C-type LPVs, recovering 28 of 32 stars with zero false positives among 23 O-type LPVs. Cross-checking all 120 non-LPV $\mathrm{C}_2$-CH giants against SIMBAD, CGCS, LAMOST DR7 and APOGEE DR17 confirms all 41 independently classified stars across the three Galactic populations as genuine carbon stars, with zero non-carbon interlopers (Extended Data Fig.~\ref{fig:ed_tess_cal}c). Even if up to 30\% of the 120-star sample---where 79 stars rest on DR4 XP spectra alone---were replaced by Ba-like interlopers in a fixed-seed contamination stress test, the median mass-function ratio remains 1.39 (95\% CI 1.33--1.48, $p=1.4\times 10^{-11}$; Extended Data Table~\ref{tab:ed3}). All 7 APOGEE DR17 CH matches satisfy $\mathrm{C/O}>1$ (median $1.32$ versus $0.69$ for 21 CN-Ba; $p=1.1\times 10^{-4}$). Because every one of these 120 stars carries a confirmed DR4 three-dimensional binary orbit, historical sources labelled generically as ``R'' or ``R4''---such as SOPS~IV~e-99, CD$-$34~4517 and C*~3207---are dynamically established as extrinsic binary CH giants rather than single helium-flash-merger early-R stars\cite{McClure1997,Izzard2007}.

\subsection*{Triple-replicated mass-function excess and circularization in Gaia DR4}

\begin{figure}[t]
\centering
\includegraphics[width=\textwidth]{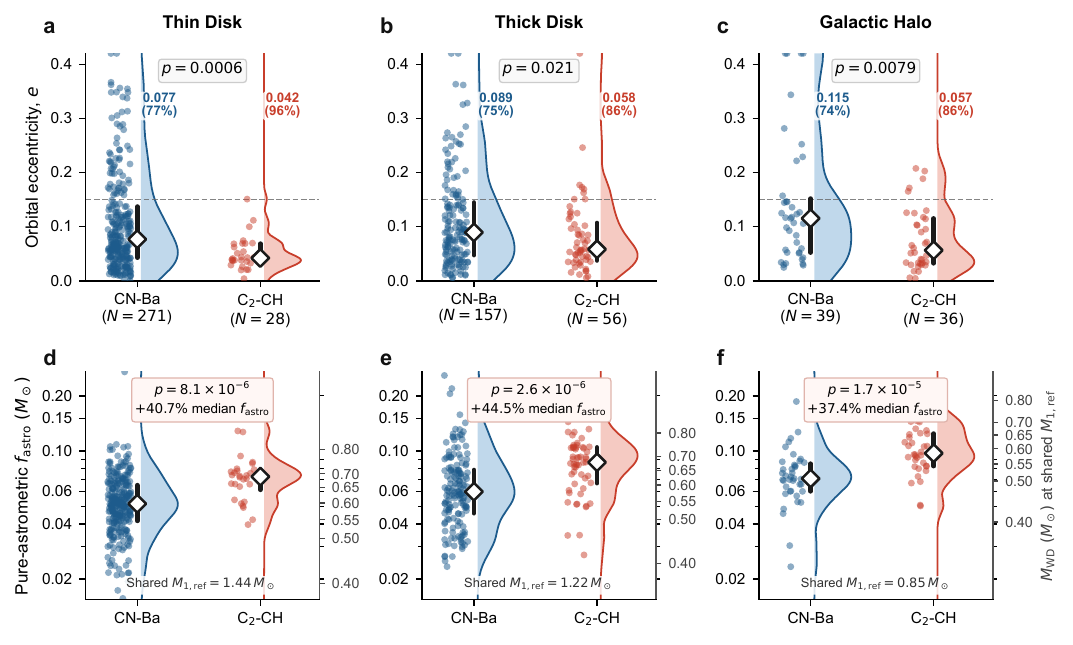}
\caption{\textbf{Eccentricities and photocentric mass functions across three Galactic populations.}
Comparison of calibrated non-LPV \texttt{AstroSpectroSB1} $\mathrm{C}_2$-strong CH giants ($\mathrm{C/O}>1$, vermilion; 41/41 independently classified stars confirmed carbon stars) against CN-strong Ba giants ($\mathrm{C/O}<1$, cobalt) independently in the Galactic Thin Disk (\textbf{a},\,\textbf{d}; $N=28$ versus $271$), Thick Disk (\textbf{b},\,\textbf{e}; $N=56$ versus $157$) and Halo (\textbf{c},\,\textbf{f}; $N=36$ versus $39$).
\textbf{a--c}, Orbital eccentricity $e$ distributions (half-violin density, jittered points, interquartile bar and median diamond; dashed line at $e=0.15$). Medians and circular fractions ($e<0.15$) are annotated alongside two-sided Mann--Whitney $p$-values.
\textbf{d--f}, Eccentricity-free, radial-velocity-free pure-astrometric mass function $\fastro = (a_0/\varpi_{\mathrm{corr}})^3/P_{\mathrm{yr}}^2$ on a logarithmic scale, with right-hand reference axes showing $\mwd$ at a shared population primary mass $M_{1,\mathrm{ref}}$ ($1.44$, $1.22$ and $0.85\,\msun$). Pure-astrometric $\fastro$ jumps by $+37.4\%$ to $+44.5\%$ ($p < 2\times 10^{-5}$) in every Galactic population.}
\label{fig:three_pop}
\end{figure}

\begin{figure}[t]
\centering
\includegraphics[width=\textwidth]{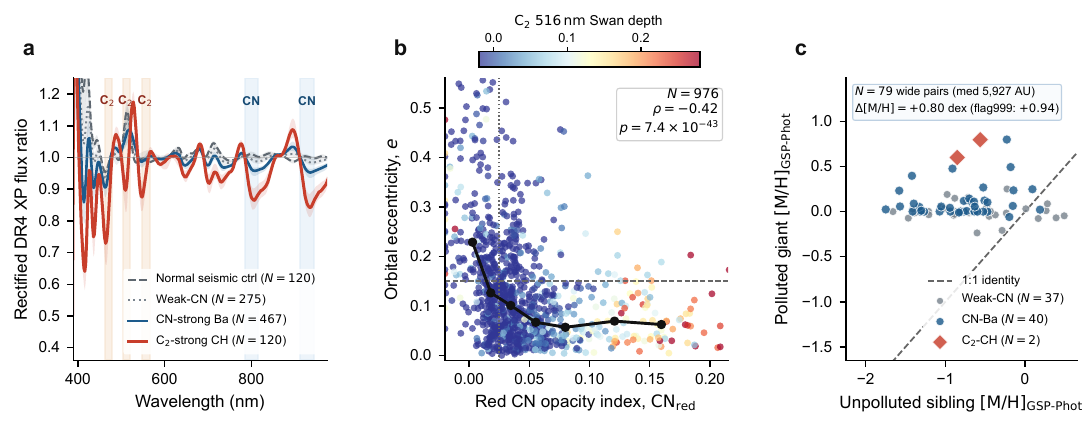}
\caption{\textbf{Continuous spectral--orbital coupling and co-eval wide-tertiary blanketing verification.}
\textbf{a}, Median rectified \textit{Gaia} DR4 \texttt{GaiaXPy 3.0.0} XP flux-ratio spectra (shaded interquartile envelopes) comparing normal seismic controls ($N=120$, dashed grey), weak-CN giants ($N=275$, dotted), CN-strong Ba giants ($N=467$, cobalt) and $\mathrm{C}_2$-strong CH giants ($N=120$, vermilion). Shaded bands mark the $\mathrm{C}_2$ Swan troughs (474, 516 and 563\,nm) and red CN bands (795 and 925\,nm).
\textbf{b}, Continuous phase diagram of red CN opacity ($\cnred$) versus orbital eccentricity across all 976 non-LPV calibrated catalog giants, coloured by $\mathrm{C}_2\,516$\,nm Swan depth (black running median; Spearman $\rho = -0.42$, $p = 7.4\times 10^{-43}$).
\textbf{c}, Internal \textit{Gaia} DR4 verification of molecular blanketing using 79 physically bound co-eval wide-tertiary siblings (\texttt{nss\_resolved\_pair}, median separation 5,927\,AU), all with calibrated XP taxonomy. Polluted giant $\mh_{\mathrm{GSP\text{-}Phot}}$ sits $+0.80$\,dex above the unpolluted solar-type sibling ($+0.94$\,dex for \texttt{flag999} triples; 73/79 above the dashed 1:1 line).}
\label{fig:continuum}
\end{figure}

Excluding all DR4-flagged LPVs to prevent intrinsic TP-AGB contamination leaves 862 calibrated non-LPV \texttt{AstroSpectroSB1} binaries (120 $\mathrm{C}_2$-CH, 467 CN-Ba and 275 weak-CN). Comparing $\mathrm{C}_2$-CH against CN-Ba binaries independently within the Galactic Thin Disk, Thick Disk and Halo uncovers a simultaneous, triple-replicated dynamical dichotomy (Fig.~\ref{fig:three_pop} and Extended Data Table~\ref{tab:ed1}). First, extrinsic carbon stars occupy systematically more circular orbits in every population. Median eccentricity falls from $0.077$ to $0.042$ in the Thin Disk (circular fraction $e<0.15$ rising from 77.5\% to 96.4\%), from $0.089$ to $0.058$ in the Thick Disk, and from $0.115$ to $0.057$ in the Halo, giving a combined drop from $0.084$ to $0.054$ ($p = 3.5\times 10^{-5}$). Across 976 non-LPV catalog giants, red CN depth anti-correlates with eccentricity ($\rho=-0.422$; Fig.~\ref{fig:continuum}a,b). Independently, 79 bound wide-tertiary siblings verify $+0.800$\,dex of blanketing in \texttt{GSP-Phot} metallicities (73/79 above unity; Fig.~\ref{fig:continuum}c).

Second, $\mathrm{C}_2$-CH binaries display a large upward jump in orbital mass function across all three Galactic populations. Spectroscopic mass functions $f(m)/\sin^3 i$ couple eccentricity through $(1-e^2)^{3/2}$ and rely on radial velocities. We therefore compute the purely geometric photocentric mass function $\fastro = (a_0 / \varpi_{\mathrm{corr}})^3 / P_{\mathrm{yr}}^2$ using per-source DR4 bias-corrected parallaxes\cite{Lindegren2026}, which aligns $\fastro$ with $f(m)/\sin^3 i$ to a median ratio of $0.9875$ across all 2,627 three-dimensional orbits versus $1.4356$ uncorrected (Extended Data Fig.~\ref{fig:ed_astro_diag}b). Pure-astrometric $\fastro$ jumps by $+40.7\%$ in the Thin Disk ($0.0725$ versus $0.0515\,\msun$), $+44.5\%$ in the Thick Disk ($0.0867$ versus $0.0600\,\msun$) and $+37.4\%$ in the Halo ($0.0972$ versus $0.0708\,\msun$), reaching $+54.5\%$ combined ($p = 2.5\times 10^{-22}$; Fig.~\ref{fig:three_pop}d--f). The parallax-free $f(m)/\sin^3 i$ independently confirms $+50.4\%$ combined ($p=8.4\times 10^{-16}$).

Crucially, because $f(m)/\sin^3 i$ is independent of parallax, the ratio $\fastro / [f(m)/\sin^3 i]$ equals $(\varpi_{\mathrm{true}} / \varpi_{\mathrm{corr}})^3$ and directly bounds any differential chromatic parallax residual between redder $\mathrm{C}_2$-CH and CN-Ba giants. Across all 587 non-LPV systems, the implied differential offset is only $+0.0054$\,mas, with 95\% bootstrap CI $[+0.0014, +0.0101]$\,mas. Within individual populations it stays between $+0.0042$ and $+0.0065$\,mas---roughly four times smaller than the $+0.043$ to $+0.057$\,mas shifts required to erase the jump (Extended Data Table~\ref{tab:ed2}). Further audits rule out inclination, threshold, parallax-SNR, goodness-of-fit, dilution, covariate, velocity and metallicity alternatives (Methods, Extended Data Fig.~\ref{fig:ed_6d} and Extended Data Table~\ref{tab:ed2}).

\subsection*{Mixed-sample TESS seismology and the shared-prior mass illusion}

\begin{figure}[t]
\centering
\includegraphics[width=\textwidth]{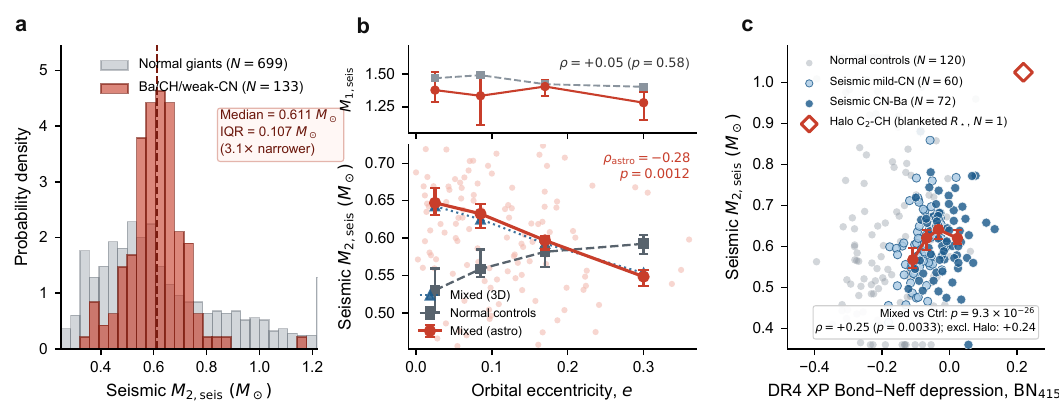}
\caption{\textbf{Companion masses and eccentricity trends in the mixed Hon et al. TESS seismic sample versus normal giant binaries.}
All panels show clean non-LPV \texttt{AstroSpectroSB1} giants with \texttt{Flag} $=1$ TESS solar-like oscillations from Hon et al.\cite{Hon2021} (72 CN-Ba, 60 weak-CN and 1 $\mathrm{C}_2$-CH).
\textbf{a}, Seismically calibrated companion mass distribution $M_{2,\mathrm{seis}}$ of Ba/CH+WD giants ($N=133$, vermilion) overlaid on normal control giant binaries ($N=699$, grey) with comparable median primary masses ($p=0.13$). Ba/CH+WD companions peak at $0.611\,\msun$ (IQR $0.107\,\msun$, $3.1\times$ narrower than controls).
\textbf{b}, Opposite-sign crossing of $M_{2,\mathrm{seis}}$ versus orbital eccentricity $e$ (error bars denote 68\% bootstrap intervals on binned medians). Pure-astrometric (vermilion circles) and three-dimensional (cobalt triangles) white-dwarf masses drop monotonically from $0.647$ to $0.549\,\msun$ ($\rho = -0.28$, $p = 0.0012$) at flat primary mass $\mseis$ (top strip; $\rho = +0.05$, $p = 0.58$), opposing the rising normal-control sequence ($0.530$ to $0.592\,\msun$, grey squares).
\textbf{c}, Direct correlation between $\mwdseis$ and DR4 XP Bond--Neff 415\,nm depression ($\bn$) across all 133 seismic Ba/CH+WD giants and 120 XP-calibrated normal seismic controls ($p = 9.3\times 10^{-26}$). Quartile medians (vermilion curve) rise directly with $\bn$ ($\rho = +0.25$, $p = 0.0033$; excluding the single blanketed-radius Halo $\mathrm{C}_2$-CH open diamond UCAC4~612-118192: $\rho = +0.24$, $p = 0.0065$).}
\label{fig:seismic}
\end{figure}

Any binary mass function $f = \mwd^3 / (M_1 + \mwd)^2$ couples companion mass $\mwd$ tightly to primary giant mass $M_1$. Cross-matching our 3,101-star catalog and 4,000 bright normal \texttt{AstroSpectroSB1} giants against the published TESS asteroseismic catalog of Hon et al.\cite{Hon2021} yields 133 clean non-LPV \texttt{Flag} $=1$ Ba/CH+WD giants (72 CN-Ba, 60 weak-CN and just 1 $\mathrm{C}_2$-CH) alongside 699 normal seismic controls (Fig.~\ref{fig:seismic}). Despite matching primary masses ($\mseis = 1.363$ versus $1.419\,\msun$), polluted companions collapse onto a narrow white-dwarf peak at $\mwdseis = 0.611\,\msun$ (pure-astrometric $0.609\,\msun$, IQR $0.552$--$0.659\,\msun$, $3.1\times$ narrower than controls; Fig.~\ref{fig:seismic}a), as also seen in \textit{Kepler} post-mass-transfer giants\cite{Li2022NA}. Thin Disk primaries outweigh Thick Disk primaries at nearly invariant white-dwarf mass (Extended Data Fig.~\ref{fig:ed_astro_diag}a). Moreover, $\mseis$ stays flat with eccentricity and $\bn$, whereas pure-astrometric $\mwdseis$ declines monotonically from $0.647\,\msun$ ($e<0.05$) to $0.549\,\msun$ ($e\ge 0.22$, $\rho=-0.277$, $p=1.2\times 10^{-3}$; Fig.~\ref{fig:seismic}b) and rises with $\bn$ ($\rho=+0.253$, $p=3.3\times 10^{-3}$; Fig.~\ref{fig:seismic}c).

Adopting the standard practice of assigning each population's empirical Hon et al. primary-mass pool (102 Thin Disk and 29 Thick Disk giants, plus an assumed $0.85\pm 0.05\,\msun$ Halo turnoff) equally to $\mathrm{C}_2$-CH and CN-Ba binaries, hierarchical maximum-likelihood deconvolution of $\log_{10}\fastro$ yields apparent white-dwarf excesses of $+0.118\pm 0.025\,\msun$ in the Thin Disk ($0.718\pm 0.025$ versus $0.600\pm 0.004\,\msun$), $+0.074\pm 0.017\,\msun$ in the Thick Disk ($0.674$ versus $0.600\,\msun$) and $+0.082\pm 0.017\,\msun$ in the Halo ($0.602$ versus $0.520\,\msun$; Extended Data Table~\ref{tab:ed1}). Taken at face value, the Thin Disk carbon-star estimate of $0.718\,\msun$ lands directly atop the open-cluster IFMR kink\cite{Marigo2020,Addari2024}. However, Hon et al.\cite{Hon2021} used high-pass-filtered \texttt{KSPSAP} light curves that attenuate oscillations below $\sim25\,\mu\mathrm{Hz}$, missing the luminous giants that dominate our CH sample; whether CH primaries share the Ba mass distribution was therefore untested.

\subsection*{Direct TESS asteroseismology of extrinsic carbon giants resolves the degeneracy}

We harvested multi-sector TESS Quick-Look Pipeline light curves for all 120 non-LPV CH stars (115 available), 39 Halo CN-Ba (35 available), 65 Disk controls and 65 Hon benchmarks (Methods). Retaining unfiltered \texttt{SAP\_FLUX} alongside \texttt{KSPSAP\_FLUX} (strictly above $30\,\mu\mathrm{Hz}$) preserves luminous giant oscillations down to $3.5\,\mu\mathrm{Hz}$. We extracted $\numax$ with a strictly nested Kallinger et al.\cite{Kallinger2014} coupled-granulation Gamma-likelihood model and derived blanketing-free infrared radii $R_{\mathrm{IR}}$ from 2MASS $K_s$ photometry and $(J-K_s)_0$ temperatures.

Four independent validation audits establish zero systematic bias across frequency, noise, radius and atmospheric chemistry (Extended Data Figs.~\ref{fig:ed_tess_cal} and \ref{fig:ed_dnu_orb}). First, our blind pipeline recovers 42 of 65 Hon et al. benchmarks, with 39 of 42 agreeing within $\pm 15\%$ (MAD 6.2\% and median ratio $1.01$ below $25\,\mu\mathrm{Hz}$). Second, 200 four-sector pure-granulation null mocks yield zero false positives (maximum null $\Delta\ln\mathcal{L}=2.13$ versus threshold $10.0$). Third, eight-band SED integration matches our infrared bolometric fluxes to $0.12\%$ differentially between $\mathrm{C}_2$-CH and CN-Ba. Fourth, to exclude any carbon-star opacity shift in surface $\numax$, we measured the interior large frequency separation $\Delta\nu$ directly by power-spectrum envelope autocorrelation across all resolved stars (Extended Data Fig.~\ref{fig:ed_dnu_orb}a). Normalized to the canonical red-giant scaling\cite{Stello2009} $\Delta\nu_{\mathrm{Stello}}(\numax)$, $\mathrm{C}_2$-CH ($N=11$, median $0.957$), CN-Ba ($N=30$, $0.961$) and Hon et al. benchmarks ($N=33$, $0.953$) are statistically indistinguishable ($p=0.89$), ruling out anomalous $\numax$ bias in carbon-rich atmospheres.

\begin{figure}[t]
\centering
\includegraphics[width=\textwidth]{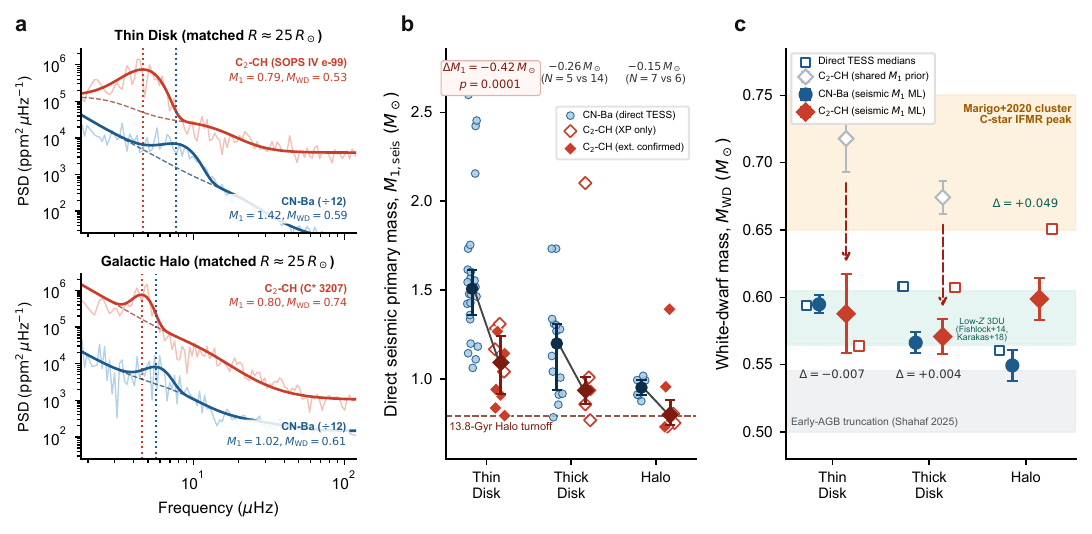}
\caption{\textbf{Direct multi-sector TESS SAP asteroseismology resolves the primary-mass versus white-dwarf-mass degeneracy.}
\textbf{a}, Representative multi-sector TESS \texttt{SAP\_FLUX} power spectral densities and strictly nested Kallinger et al.\cite{Kallinger2014} fits comparing radius-matched ($R_{\mathrm{IR}} \approx 25\,R_\odot$) $\mathrm{C}_2$-CH (vermilion) and CN-Ba (cobalt, shifted down by $12\times$ for clarity) binaries in the Thin Disk (top: externally confirmed binary carbon star SOPS~IV~e-99, $\numax=4.6\,\mu\mathrm{Hz}$, $M_1=0.79\,\msun$ versus TIC~282923567, $\numax=7.7\,\mu\mathrm{Hz}$, $M_1=1.42\,\msun$) and Galactic Halo (bottom: C*~3207, $M_1=0.80\,\msun$, $\mwd=0.74\,\msun$ versus TIC~38844610, $M_1=1.02\,\msun$, $\mwd=0.61\,\msun$). Dashed lines show granulation backgrounds and vertical dotted lines mark $\numax$.
\textbf{b}, Direct seismic primary masses $\mseis$ across all 67 newly weighed multi-sector detections (22 $\mathrm{C}_2$-CH: filled diamonds denote 11 externally confirmed carbon stars, open diamonds XP-only; 45 matched CN-Ba circles; dark symbols and bars denote medians and interquartile ranges). Thin Disk $\mathrm{C}_2$-CH primaries are $-0.42\,\msun$ lighter than matched CN-Ba giants ($1.09$ versus $1.51\,\msun$, $p=1.4\times 10^{-4}$), while Halo $\mathrm{C}_2$-CH primaries sit at the 13.8-Gyr turnoff ($0.80\,\msun$, dashed line).
\textbf{c}, Collapse of the apparent Thin and Thick Disk white-dwarf mass peaks under class-specific seismic calibration. Open grey diamonds show the naive hierarchical maximum-likelihood $\mathrm{C}_2$-CH means under shared oxygen-rich $M_1$ priors ($0.718$ and $0.674\,\msun$, overlapping the amber open-cluster IFMR kink\cite{Marigo2020}); dashed red arrows trace their collapse to solid vermilion diamonds under directly measured class-specific seismic $M_1$ pools ($0.588\pm 0.029$ versus $0.595\pm 0.007\,\msun$ in the Thin Disk, $\Delta=-0.007\,\msun$; $0.571\pm 0.013$ versus $0.566\pm 0.008\,\msun$ in the Thick Disk, $\Delta=+0.004\,\msun$). Open squares mark direct star-by-star TESS medians. In the turnoff-pinned Halo, a suggestive $+0.049\pm 0.019\,\msun$ excess ($0.599$ versus $0.549\,\msun$; direct medians $0.651$ versus $0.560\,\msun$) lies between the low-metallicity 3DU band\cite{Fishlock2014,Karakas2018} (teal) and early-AGB binary truncation\cite{Shahaf2025} (grey).}
\label{fig:ifmr}
\end{figure}

Applying this blind detection gate and visual power-spectrum vetting yields 67 unambiguous multi-sector detections across all three populations (Fig.~\ref{fig:ifmr}a). The sample comprises 22 non-LPV $\mathrm{C}_2$-CH giants---10 Thin Disk, 5 Thick Disk and 7 Halo, including 11 classically named carbon/CH/CEMP prototypes---alongside 45 matched CN-Ba controls (25 Thin Disk, 14 Thick Disk and 6 Halo). This direct seismic cohort reproduces the full-catalog mass-function jump, with $\fastro = 0.0853$ versus $0.0529\,\msun$ ($+61.1\%$ combined and $+52.1\%$ in the Thin Disk). Moreover, detected and non-detected Thin Disk $\mathrm{C}_2$-CH targets share identical mass functions ($0.0721$ versus $0.0730\,\msun$), confirming zero orbital detection bias.

Direct asteroseismic weighing resolves the Disk mass-function anomaly decisively (Fig.~\ref{fig:ifmr}b,c and Extended Data Table~\ref{tab:ed1}). At matched radii of $25.6$ versus $26.8\,R_\odot$, Thin Disk $\mathrm{C}_2$-CH primaries are dramatically less massive than Thin Disk CN-Ba primaries: median $\mseis = 1.092\,\msun$ (IQR $0.92$--$1.24\,\msun$) versus $1.507\,\msun$ (IQR $1.36$--$1.61\,\msun$), a deficit of $\Delta M_1 = -0.415\,\msun$ (95\% CI $[-0.639, -0.211]\,\msun$, Mann--Whitney $p = 1.4\times 10^{-4}$). Pure interior mean-density masses $M_{1,\Delta\nu} \propto (\Delta\nu/f_{\Delta\nu})^2 R_{\mathrm{IR}}^3$ independently reproduce this Thin Disk deficit without $\numax$, giving $0.941$ versus $1.504\,\msun$ ($p = 9.1\times 10^{-5}$; Extended Data Fig.~\ref{fig:ed_dnu_orb}b). It persists across all 8 of 8 radius-matched pairs ($1.155$ versus $1.560\,\msun$), in eight-band SED masses ($1.109$ versus $1.514\,\msun$) and among the six externally confirmed Thin Disk carbon stars ($0.925$ versus $1.507\,\msun$). Thick Disk $\mathrm{C}_2$-CH primaries shift downward in parallel from $1.199$ to $0.936\,\msun$, yielding a combined Disk drop from $1.423$ to $1.008\,\msun$.

Consequently, seismically weighed white-dwarf masses in Galactic Disk $\mathrm{C}_2$-CH and CN-Ba binaries are statistically indistinguishable. Median $\mwdseis$ is $0.564$ versus $0.594\,\msun$ in the Thin Disk ($0.597$ versus $0.594\,\msun$ for externally confirmed carbon stars), $0.607$ versus $0.608\,\msun$ in the Thick Disk, and $0.577$ versus $0.595\,\msun$ across the combined Disk. Class-specific hierarchical deconvolution eliminates the apparent Disk peaks (Fig.~\ref{fig:ifmr}c). The Thin Disk $\mathrm{C}_2$-CH mean collapses from $0.718$ to $0.588\pm 0.029\,\msun$ versus $0.595\pm 0.007\,\msun$ for CN-Ba ($\Delta\mu_{\mathrm{WD}} = -0.007\pm 0.030\,\msun$, joint bootstrap 95\% CI $[-0.080, +0.052]\,\msun$). The Thick Disk contrast collapses identically to $0.571\pm 0.013$ versus $0.566\pm 0.008\,\msun$ ($\Delta\mu_{\mathrm{WD}} = +0.004\pm 0.015\,\msun$, 95\% CI $[-0.055, +0.080]\,\msun$).

In the ancient Galactic Halo, direct asteroseismology pins six of seven Halo $\mathrm{C}_2$-CH primaries tightly at the $\sim 12$\,Gyr red-giant turnoff across $0.73$--$0.96\,\msun$, with an overall median of $0.799\,\msun$. The sole outlier is the evolved mass-transfer blue straggler HE~1425$-$2052 at $1.39\,\msun$, consistent with the high binary-product fraction among metal-poor TESS giants\cite{Marasco2025}, whereas the six Halo CN-Ba primaries sit slightly higher at median $0.951\,\msun$. Because Halo carbon giants cannot drop below the $\sim 0.79\,\msun$ Hubble-time turnoff floor, class-specific seismic deconvolution across all 36 Halo $\mathrm{C}_2$-CH and 39 Halo CN-Ba binaries retains a modest, suggestive white-dwarf excess of $\Delta\mu_{\mathrm{WD}} = +0.049\pm 0.019\,\msun$: $0.599\pm 0.016$ versus $0.549\pm 0.011\,\msun$, with 95\% CI $[-0.004, +0.114]\,\msun$. Direct seismic medians show the same direction ($0.651$ versus $0.560\,\msun$). Restricting to pure accreted Halo orbits ($v_{\mathrm{tot}}>220\,\mathrm{km\,s}^{-1}$) preserves the $+41.7\%$ mass-function jump, whereas excluding HE~1425$-$2052 softens the hierarchical contrast to $+0.027\pm 0.018\,\msun$ (95\% CI $[-0.013, +0.087]\,\msun$), indicating that larger Halo seismic samples will be required to test whether this offset persists.

\subsection*{Envelope-dilution selection, donor-mass scaling and DR4 mass-prior bias}

Combining \textit{Gaia} DR4 orbital demographics with direct multi-sector TESS asteroseismology resolves a central tension between single-star cluster white dwarfs and post-mass-transfer binaries. First, our Thin Disk upper limit ($\Delta\mu_{\mathrm{WD}} < +0.052\,\msun$ at 97.5\% confidence, around a mean of $0.59\,\msun$) shows that Disk extrinsic carbon-star binaries exhibit no detectable white-dwarf excess and do not generally populate the $0.70$--$0.75\,\msun$ open-cluster IFMR kink\cite{Marigo2020,Addari2024,Miller2026}. Instead, their $+41$--$45\%$ orbital mass-function jump arises predominantly from envelope-dilution selection\cite{Dimoff2025,Sarmah2026}. A straightforward natal-oxygen budget illustrates this mechanism. Adopting a red-giant core mass of $\sim 0.35\,\msun$, the $-0.415\,\msun$ Thin Disk primary-mass deficit shrinks the convective envelope $M_{\mathrm{env}} = M_1 - M_{\mathrm{core}}$ by a factor of $1.56$, from $1.16$ to $0.74\,\msun$. Combined with the $-0.30$\,dex Disk metallicity offset ($\feh = -0.65$ versus $-0.35$, lowering natal oxygen abundance by $\sim 1.5$--$1.9\times$), the native oxygen reservoir of a Disk $\mathrm{C}_2$-CH recipient is $2.4$--$3.0\times$ smaller than that of a CN-Ba giant. Transferring the same carbon mass from an identical $\sim 0.59\,\msun$ white-dwarf donor can therefore readily lift $\mathrm{C/O}$ from $0.69$ across unity to the observed median of $1.32$. This is consistent with the $[s/\mathrm{Fe}]$--$M_1$ anti-correlation in TESS Ba giants\cite{Sarmah2026} and complements recent \textit{Gaia} Ba/CH dwarf surveys\cite{Rekhi2026}. It also agrees with wind Roche-lobe overflow and carbon-dust driving\cite{MohamedPodsiadlowski2007,SaladinoPols2019,Krynski2025,MathieuPols2025}. Three-dimensional Galactic orbit integrations across all 587 non-LPV DR4 binaries independently verify these older stellar ages (Extended Data Fig.~\ref{fig:ed_dnu_orb}c): vertical excursions $z_{\max}$ are $+50\%$ higher within the Thin Disk ($0.661$ versus $0.441$\,kpc, $p=0.014$) and $+69\%$ higher in the Thick Disk ($1.271$ versus $0.754$\,kpc, $p=2.7\times 10^{-5}$).

Second, our 176 unique Disk seismic Ba/CH+WD binaries allow us to distinguish quantitatively between lower initial donor masses and binary AGB truncation (Extended Data Fig.~\ref{fig:ed_eiv}). In wide post-AGB binaries, avoiding unstable common-envelope inspiral requires an accretor-to-donor mass ratio $q = M_1/M_{i,\mathrm{donor}} \gtrsim 0.4$\cite{Yamaguchi2025}, bounding donor initial mass to $M_1 < M_{i,\mathrm{donor}} \lesssim M_1/0.4$. Fitting an exact per-star errors-in-variables latent-$M_1$ joint likelihood across our 131 Thin Disk seismic binaries detects a $4.2\sigma$ positive $M_1$--$\mwd$ correlation ($\beta_{M_1} = +0.214$; $3.4\sigma$ with an added 5\% systematic $M_1$ floor; $2.8\sigma$ across all 176 Disk binaries). Along this latent track, $\mwd$ rises smoothly from $0.557\,\msun$ at $M_1=1.0\,\msun$ to $0.599\,\msun$ at $1.4\,\msun$ and $0.646\,\msun$ at $2.0\,\msun$, while remaining flat across orbital periods $P = 200$--$6,000$\,d ($\beta_P = +0.014$, $0.9\sigma$). At matched primary mass across $0.75$--$1.35\,\msun$, Thin Disk $\mathrm{C}_2$-CH ($0.564\,\msun$) and CN-Ba ($0.581\,\msun$) white dwarfs are indistinguishable ($p=0.88$). Conversely, the 42 non-CH Disk control giants with $M_1 \ge 1.65\,\msun$---whose evolved donors necessarily exceeded $1.65\,\msun$ inside the near-solar cluster kink window---host substantially heavier white dwarfs at median $0.667\,\msun$ (95\% CI $0.650$--$0.680\,\msun$; versus $0.566\,\msun$ for $M_1 < 1.35\,\msun$, $p=5.0\times 10^{-11}$), with identical medians below and above $1,200$\,d ($0.668$ versus $0.667\,\msun$). Information-criterion model comparison accordingly prefers the $M_1$-only model over the full model ($\Delta$BIC $=-4.0$ Thin Disk, $-4.4$ Disk) while strongly disfavouring the period-only variant ($+12.6$ and $+2.7$; Extended Data Table~\ref{tab:ed3}). Weighting single-star IFMRs\cite{Cummings2018,Marigo2020} by a Kroupa initial mass function over $q \in [0.4, 1.0]$ predicts a parallel rise from $0.61\,\msun$ at $M_1=1.0\,\msun$ to $0.75$--$0.76\,\msun$ at $2.0\,\msun$. Lower initial donor masses---inferred via lower primary masses---therefore account for most of why Disk $\mathrm{C}_2$-CH white dwarfs remain near $0.57$--$0.60\,\msun$, while the $0.033$--$0.083\,\msun$ offset of even $M_1 \ge 1.65\,\msun$ non-CH binaries below the $0.70$--$0.75\,\msun$ cluster band bounds any binary AGB truncation to a moderate level between strong-truncation models\cite{Shahaf2024,Shahaf2025,Ironi2025,Yamaguchi2026c} and near-single-star late-TP-AGB predictions\cite{Shi2026}.

Third, the suggestive $+0.049\,\msun$ contrast in the Halo ($0.599$ versus $0.549\,\msun$, or $+0.027\,\msun$ excluding HE~1425$-$2052) aligns naturally with efficient low-metallicity third dredge-up and early-AGB truncation in Halo CN-Ba systems\cite{Fishlock2014,Cristallo2015,Karakas2018,Shahaf2025,Zepeda2023}. Across all 190 unique seismically weighed polluted binaries---combining 133 Hon et al. giants with 57 newly detected systems---direct $\mwdseis$ still declines monotonically with eccentricity from $0.621\,\msun$ ($e<0.05$) to $0.549\,\msun$ ($e\ge 0.22$, $\rho=-0.160$, $p=0.028$), confirming that circularization tracks stronger binary interaction and modest remnant-mass shifts at fixed primary mass.

Finally, our experiment sounds a timely methodological warning for the \textit{Gaia} DR4 compact-object era. Applying an empirical, population-matched TESS primary-mass prior from oxygen-rich giants to a chemically selected carbon-star subsample manufactured a spurious $+0.118\,\msun$ ($4.7\sigma$) Thin Disk companion-mass peak---precisely mimicking a landmark astrophysical feature---because chemical selection coupled tightly to recipient mass and age. Together with recent \textit{Gaia} compact-object recalibrations\cite{Hey2025,Stevenson2026}, our results establish that direct asteroseismology of the target stellar class itself is indispensable whenever \textit{Gaia} DR4 orbital mass functions are converted into compact-remnant masses.

\clearpage
\small\linespread{1.06}\selectfont
\section*{Methods}

\subsection*{All-sky DR4 sample construction, control baseline and contaminant vetting}
Classical Ba and CH stars were historically established as post-mass-transfer binaries containing white-dwarf remnants from long-term radial-velocity monitoring and heavy-element abundance analyses\cite{Keenan1942,Bidelman1951,McClure1980,McClure1984,Jorissen1998,Escorza2019,Escorza2020,Roriz2021,Karinkuzhi2021,Cseh2022}, shaped by dust-driven TP-AGB winds and interacting binary outflows\cite{VassiliadisWood1993,BermudezBustamante2020}. Starting from the complete \textit{Gaia} DR4\cite{GaiaDR42026} non-single-star (\texttt{nss\_two\_body\_orbit}) and astrophysical-parameter archives (\texttt{ap\_rvs}, \texttt{ap\_xp})\cite{Arenou2026,Babusiaux2026b,RecioBlanco2023,Andrae2023,Heiter2026,Palicio2026}, we extracted all 117,224 cool giant plus faint-companion binaries and defined a uniform core giant pool of 77,710 systems satisfying $\teff < 4,800$\,K, $\logg < 3.0$, dark companion mass $0.30 \le m_2/\msun \le 1.40$, photocentric flux ratio $<0.06$, and flux-ratio upper bound $<0.16$. Within this core pool, candidate extrinsic Ba/CH+WD giants were selected without external abundance cuts via two broadband molecular-blanketing channels: (i) joint \texttt{GSP-Spec} $\alpha$-element depression ($[\alpha/\mathrm{Fe}]_{\mathrm{spec}} \le -0.15$) combined with elevated \texttt{GSP-Phot} pseudo-metallicity, or (ii) severe \texttt{GSP-Spec} molecular-mismatch broadening flags (\texttt{flag999}\cite{Palicio2026}, 1,161 catalog stars total) paired with high $\mh_{\mathrm{GSP\text{-}Phot}}$ ($N=168$ flag-only boundary stars). Removing 46 systems with measured $G$-band photometric scatter exceeding 0.05\,mag from 3,147 chemical candidates yields our final 3,101-star catalog (2,627 \texttt{AstroSpectroSB1} three-dimensional orbits; Supplementary Data~1). Excluding the 3,101 candidates and enforcing chemically normal parameters (non-\texttt{flag999}, $[\alpha/\mathrm{Fe}]_{\mathrm{spec}} > -0.10$, $\mh_{\mathrm{GSP\text{-}Phot}} < 0.20$) on the same 77,710-star core pool defines our 57,431-star normal comparison giant baseline (Extended Data Fig.~\ref{fig:ed_erasure}a). Galactic populations (Thin Disk, Thick Disk and Halo) are assigned from $(U_{\mathrm{LSR}}, V_{\mathrm{LSR}}, W_{\mathrm{LSR}})$ space velocities\cite{Schonrich2010,Bensby2014}.

Cross-matching the 3,101 catalog stars against GALAH DR3\cite{Buder2021} and APOGEE DR16/DR17\cite{Abdurrouf2022} yields 159 stars (5.1\%; median $G=12.04$ versus $12.35$ in the full catalog) with published high-resolution Ba or Ce abundances, of which 149 (93.7\%) exceed our $s$-process enrichment thresholds ($\mathrm{[Ba/Fe]} > +0.50$ or $\mathrm{[Ce/Fe]} > +0.30$; catalog field \texttt{external\_ba\_ce\_status} labels the 149 enriched, 10 below-threshold and 2,942 unmeasured sources). Auditing all 3,101 stars across eight DR4 variability, emission and multiplicity tables via the ESA \textit{Gaia} TAP service gives 0 matches in \texttt{vari\_eclipsing\_binary}, 0 in \texttt{vari\_compact\_companion} (associated with dormant compact-object searches\cite{Mazeh2026}), 0 in \texttt{vari\_rotation\_modulation}, 0 in \texttt{ap\_emission}, 1 symbiotic candidate in \texttt{ap\_class} (0 among \texttt{AstroSpectroSB1}), 5 in \texttt{nss\_multiple\_orbits}, 93 in \texttt{nss\_resolved\_pair}, 2,382 explicitly flagged \texttt{NON\_VARIABLE}, and 235 flagged in \texttt{vari\_long\_period\_variable} (\texttt{in\_dr4\_lpv})\cite{Gavras2026,Mowlavi2026,Merc2026,Chornay2026}. All CH--Ba comparisons exclude DR4-flagged LPVs.

\subsection*{Spectroscopic pipeline molecular-blanketing erasure audit}
To quantify how automated spectroscopic pipelines respond to strong CN and $\mathrm{C}_2$ blanketing (Extended Data Fig.~\ref{fig:ed_erasure}b), we audited (i) all 3,461 clean GALAH DR3 cool Ba giants matched into GALAH DR4\cite{Buder2021,Buder2025}, (ii) \textit{Gaia} DR4 \texttt{ApChem} cerium coverage across our 3,101 catalog stars and 86 APOGEE-confirmed $\mathrm{[Ce/Fe]} > +0.50$ giants\cite{RecioBlanco2023,Vitali2026,Fabricius2026}, and (iii) APOGEE DR17 ASPCAP cerium masking across 135 catalog matches\cite{Abdurrouf2022}. Among 676 clean DR3 strong-Ba giants ($\mathrm{[Ba/Fe]}_{\mathrm{DR3}} > +1.00$), 220 (32.5\%) drop below $+0.30$\,dex or lack Ba in DR4 (128 unflagged collapses [18.9\%], 73 flagged drops and 19 missing DR4 Ba measurements, alongside concurrent drops of $-0.22$\,dex in Y and $-0.42$\,dex in La), while DR4 $\mathrm{[Ba/Fe]}$ exhibits a sample maximum at $+1.438$\,dex (zero stars $\ge +1.50$\,dex versus 193 in DR3). Restricting strictly to the 613 stars sharing identical observation identifiers (\texttt{sobject\_id}) across releases yields 197 discrepancies (32.1\%); in the separate clean two-release tail test at identical \texttt{sobject\_id}, 118/431 DR3-strong stars fall below $+0.30$\,dex in DR4 versus 10/82 in the reverse direction. In DR4 \texttt{ApChem}, 81 of 86 APOGEE $\mathrm{[Ce/Fe]} > +0.50$ giants (94.2\%) lack joint raw and calibrated Ce (0 of 1,161 \texttt{flag999} stars have raw \texttt{cefe\_gspspec}, compounding the DR4 catalogue-validation cerium calibration issue\cite{Fabricius2026}), and all five recovered Ce pairs carry non-zero Ce upper-limit/uncertainty flags (10, 10, 22, 20 and 21; median offset $-0.46$\,dex is indicative only). APOGEE DR17 masks Ce in 35 of 135 catalog matches (25.9\%).

\subsection*{DR4 BP/RP spectral calibration, taxonomy and external carbon-star purity}
Continuous mean BP/RP spectra (\texttt{XpContinuousMeanSpectrum}) were harvested from the ESA \textit{Gaia} DR4 Parquet archive with 100\% retrieval across every targeted cohort (1,252 spectra total: 1,102 catalog stars spanning all 515 \texttt{flag999} $\mh_{\mathrm{GSP\text{-}Phot}} \ge 0.35$, all 137 Halo, all 177 extreme-$[\alpha/\mathrm{Fe}] \le -0.35$, all 168 flag-only, all 145 TESS seismic matches, all 79 wide-tertiary primaries and an unbiased 100-star random draw; plus 120 stratified normal TESS controls and 30 spectral templates; Extended Data Fig.~\ref{fig:ed_pe_arch}). All spectra were externally flux-calibrated onto 380--1,000\,nm using \texttt{GaiaXPy 3.0.0} (\texttt{release="dr4"})\cite{DeAngeli2023,Montegriffo2026}, divided by an unpolluted giant template and continuum-rectified. Fixed band-depth thresholds classify $\mathrm{C}_2$-CH ($\mathrm{C}_2\,474 \ge 0.12$ and $\mathrm{C}_2\,516 \ge 0.05$; 162 stars total, 120 non-LPV \texttt{AstroSpectroSB1}), CN-Ba (not $\mathrm{C}_2$-CH and $\cnred \ge 0.025$; 467 non-LPV \texttt{AstroSpectroSB1}) and weak-CN (otherwise; 275 non-LPV \texttt{AstroSpectroSB1}). Reclassifying all 862 non-LPV \texttt{AstroSpectroSB1} stars at Swan thresholds $(0.10,0.04)$, $(0.12,0.05)$ and $(0.14,0.06)$ yields 132/455, 120/467 and 113/474 CH/Ba candidates with invariant median $\fastro$ ratios of 1.547, 1.545 and 1.541.

To validate the purity of the 120 non-LPV \texttt{AstroSpectroSB1} $\mathrm{C}_2$-CH stars independently of LPVs, we cross-matched all 120 stars (3--5\,arcsec radius) against SIMBAD spectral types, the General Catalog of Galactic Carbon Stars (CGCS, \texttt{III/227})\cite{Alksnis2001}, Abia et al.\cite{Abia2022}, Ji et al.\cite{Ji2016}, LAMOST DR7 LRS (\texttt{V/156/dr7lrs}) and APOGEE DR17 (\texttt{III/286/catalog}, computing $\mathrm{C/O} = 10^{\mathrm{[C/Fe]}-\mathrm{[O/Fe]}-0.26}$; also cross-matched for all 467 CN-Ba stars). Every single classified star across these archives is confirmed carbon-rich (41/41 unique stars = 100.0\% across 10 Thin Disk, 15 Thick Disk and 16 Halo stars, comprising 32/32 SIMBAD, 9/9 LAMOST DR7 \texttt{subClass = Carbon}, 7/7 APOGEE DR17 $\mathrm{C/O}>1.0$, 16 CGCS, 4 Abia et al. and 4 Ji et al.; frozen in \texttt{data/na\_ch120\_external\_purity\_and\_co.csv} and \texttt{data/na\_apogee\_co\_ch\_ba.csv}). Individual prototypes independently confirm DR4 orbits and CH classifications: for Thin Disk CH prototype BD+57~2161, our DR4 orbital period ($542.7$\,d) matches ground-based CORAVEL radial-velocity monitoring ($541$\,d)\cite{Sperauskas2016}, while Halo carbon giant HE~1425$-$2052 is a classically catalogued high-latitude CH star\cite{Goswami2005}.

\subsection*{Orbital mass functions, chromatic parallax bounds and covariate robustness}
For every \texttt{AstroSpectroSB1} binary we compute both $f(m)/\sin^3 i = C_{\mathrm{FM}}\, P\, K_1^3 (1-e^2)^{3/2} / |\sin i|^3$ ($C_{\mathrm{FM}} = 1.03614907 \times 10^{-7}\,\msun\,\mathrm{d}^{-1}\,(\mathrm{km\,s}^{-1})^{-3}$) and $\fastro = (a_0 / \varpi_{\mathrm{corr}})^3 / P_{\mathrm{yr}}^2$, where $\varpi_{\mathrm{corr}} = \varpi - \Delta\varpi_{\mathrm{bias}}$ applies each source's DR4 \texttt{tentative\_parallax\_bias} (median $-0.0601$\,mas)\cite{Lindegren2026}. Because bright, red DR4 stars can carry colour-dependent parallax zero-point residuals\cite{Fabricius2026}, while $f(m)/\sin^3 i$ is independent of parallax, $\Delta\varpi_i = \varpi_{\mathrm{corr},i}\,[(\fastro/[f(m)/\sin^3 i])_i^{1/3} - 1]$ directly measures each system's implied residual parallax offset (zero luminous companion light). Bootstrapping the median difference $\Delta\varpi_{\mathrm{CH}} - \Delta\varpi_{\mathrm{Ba}}$ (4,000 draws) bounds differential chromatic parallax residuals to $+0.0054$\,mas (95\% CI $[-0.0008, +0.0147]$) in the Thin Disk, $+0.0042$\,mas ($[-0.0030, +0.0100]$) in the Thick Disk and $+0.0065$\,mas ($[-0.0066, +0.0256]$) in the Halo ($+0.0054$\,mas combined, 95\% CI $[+0.0014, +0.0101]$), far below the $+0.057$, $+0.046$ and $+0.043$\,mas CH-only shifts needed to equalize population medians. Companion mass $\mwd$ is the unique positive real root of $\mwd^3 - f\mwd^2 - 2f M_1 \mwd - f M_1^2 = 0$.

Within each population, eccentricity reductions yield Mann--Whitney $p = 5.6\times 10^{-4}$ (Thin Disk), $0.021$ (Thick Disk) and $7.9\times 10^{-3}$ (Halo), while $\fastro$ jumps yield $p = 8.1\times 10^{-6}$, $2.6\times 10^{-6}$ and $1.7\times 10^{-5}$ ($f(m)/\sin^3 i$: $p = 3.1\times 10^{-4}$, $1.6\times 10^{-4}$ and $5.8\times 10^{-4}$). The orbital excess is insensitive to inclination ($|\sin i| = 0.931$ versus $0.919$, $p=0.17$), parallax SNR ($>15$: $p=6.5\times 10^{-21}$), astrometric goodness-of-fit (\texttt{gof} $<5$: $p=2.9\times 10^{-22}$), ultra-clean single-model filtering (91 CH versus 334 Ba: $p_{\mathrm{astro}}=3.4\times 10^{-18}$), 1-to-1 six-dimensional matching on $(\log P, M_{G,0}, G, v_{\mathrm{tot}}, |z|, |\sin i|)$ (115 balanced pairs, all covariate $p=0.46$--$0.91$: Wilcoxon $p_e=9.8\times 10^{-5}$, $p_{\mathrm{astro}}=9.4\times 10^{-8}$; Extended Data Fig.~\ref{fig:ed_6d}), four narrow total-velocity slices ($+24\%$ to $+52\%$), six-covariate linear regression ($+0.132\pm 0.016$\,dex, HC3 $t=+8.12$, $p=2.7\times 10^{-15}$), and a matched external metallicity slice ($-1.0\le\feh\le -0.3$: $p=0.021$). Across all Disk stars with external spectroscopy, $\mathrm{C}_2$-CH giants have median $\feh = -0.65$ ($N=8$) versus $-0.35$ for CN-Ba ($N=37$, $p=1.5\times 10^{-3}$; $-0.67$ versus $-0.40$ across all populations, $p=7.2\times 10^{-4}$).

\subsection*{Direct multi-sector TESS SAP asteroseismology, scaling checks and infrared/SED radii}
For the mixed benchmark sample, cross-matching our catalog and 4,000 bright ($G<11.2$) normal \texttt{AstroSpectroSB1} giants against Hon et al.\cite{Hon2021,Ricker2015} ($0.4<\mseis/\msun<4.5$) yields 133 clean non-LPV \texttt{Flag} $=1$ Ba/CH+WD binaries (72 CN-Ba, 60 weak-CN, 1 $\mathrm{C}_2$-CH) and 699 normal controls, with seismic primary masses following\cite{KjeldsenBedding1995,Hon2021}
\begin{equation}
\frac{\mseis}{\msun} = \left(\frac{\numax}{3090\,\mu\mathrm{Hz}}\right)\left(\frac{R_\star}{R_\odot}\right)^2\left(\frac{\teff}{5772\,\mathrm{K}}\right)^{1/2}.
\end{equation}
Excluding the single Halo $\mathrm{C}_2$-CH giant UCAC4~612-118192 from the 133 Hon et al. giants preserves both the $e$--$\mwdseis$ ($p=1.4\times 10^{-3}$) and $\bn$--$\mwdseis$ ($p=6.5\times 10^{-3}$) correlations. To measure $\mseis$ directly for non-LPV $\mathrm{C}_2$-CH giants (mostly $R_\star \approx 10$--$35\,R_\odot$, $\numax \approx 4$--$38\,\mu\mathrm{Hz}$) and radius-matched CN-Ba controls across all three populations, we cross-matched TIC~v8.2\cite{Stassun2019} and downloaded all available TESS QLP\cite{Huang2020} multi-sector FITS light curves (Sectors 1--98) from the public AWS S3 archive (\texttt{stpubdata.s3.amazonaws.com/mast/hlsp/qlp/}), obtaining stitched multi-sector light curves for 115 of all 120 non-LPV $\mathrm{C}_2$-CH binaries, 35 of all 39 Halo CN-Ba binaries, 65 luminous Disk CN-Ba controls and 65 Hon et al. calibration stars spanning $\numax = 6.9$--$76.5\,\mu\mathrm{Hz}$. Cross-checking \textit{Gaia}, TIC and HD identifiers confirms zero overlap between our 67 newly weighed TESS binaries and the 31 bright SPOC Ba giants of Sarmah et al.\cite{Sarmah2026}.

For each star, \texttt{QUALITY} $=0$ data per TESS orbit were sigma-clipped, linearly detrended and stitched into contiguous blocks ($<10$\,d gaps) to compute duration-weighted, Parseval-calibrated Lomb--Scargle power spectral densities (PSDs) on both \texttt{SAP\_FLUX} ($1.6$--$220\,\mu\mathrm{Hz}$) and \texttt{KSPSAP\_FLUX} ($15$--$220\,\mu\mathrm{Hz}$, restricted strictly to $\numax > 30\,\mu\mathrm{Hz}$ to exclude the QLP high-pass filter roll-on), with isolated coherent narrow spikes ($>9\times$ local 21-bin median at $>8\,\mu\mathrm{Hz}$) pre-whitened. Log-spaced PSD bins with exact multi-block effective degrees of freedom were fitted via Gamma maximum likelihood comparing a strictly nested Kallinger et al.\cite{Kallinger2014} two-component granulation plus red-noise background null ($H_0$: $b_2/b_1 \approx 3.0$, $a_2/a_1 \approx 1.0$) against the same background plus a Gaussian oscillation excess ($H_1$: $\sigma_{\mathrm{env}} \approx 0.25\,\numax^{0.88}$, soft granulation coupling $b_1 \approx 0.317\,\numax^{0.97}$, and Yu et al.\cite{Yu2018} envelope-height consistency $|\log_{10}(H/H_{\mathrm{Yu}})|\le 1.2$). Stars pass automatic detection when $\Delta\ln\mathcal{L} \ge 10.0$, height-to-background ratio $\mathrm{HBR}\ge 0.65$, $\ge 5$ coherent excess bins, $\sigma_{\numax}/\numax < 20\%$, $3.5 \le \numax/\mu\mathrm{Hz} \le 165$, excluding Continuous Viewing Zone ($\ge 20$ sectors) stars near the $11.3\,\mu\mathrm{Hz}$ QLP alias, and $0.45 \le \mseis/\msun \le 3.2$. Applying the exact same pipeline to 200 synthetic four-sector pure-granulation light-curve power spectra (zero oscillation power, spanning $\numax=5$--$60\,\mu\mathrm{Hz}$) produces 0/200 false positives (0.0\% FPR at both $\Delta\ln\mathcal{L}\ge 10.0$ and $\ge 9.0$; 95th percentile null $\Delta\ln\mathcal{L}=0.79$, maximum $2.13$; \texttt{data/na\_tess\_null\_fpr\_audit.json}). Every one of the 67 resulting CH and Ba detections was visually inspected and confirmed to display a genuine solar-like oscillation hump (\texttt{data/na\_tess\_direct\_ch\_ba\_seismic.csv} and \texttt{data/na\_tess\_hon\_blind\_calibration.csv}); lowering the detection threshold to $\Delta\ln\mathcal{L}\ge 9.0$ adds two further clean \texttt{SAP} carbon stars (Thin Disk TIC~158939346, $M_1=0.95\,\msun$; Halo TIC~412900198, $M_1=0.74\,\msun$) and strengthens the combined mass deficit ($p=5.9\times 10^{-5}$).

Four asteroseismic-scaling safeguards confirm that our Disk primary-mass deficit is immune to luminous-giant, evolutionary-state, metallicity and binary-tide biases. First, whereas pure seismic radii ($R_{\mathrm{seis}} \propto \numax \Delta\nu^{-2}$) can overestimate luminous-giant masses below $\numax \approx 23\,\mu\mathrm{Hz}$ by 6--8\%, anchoring surface gravity $g_{\mathrm{seis}} \propto \numax \teff^{1/2}$ directly to fundamental \textit{Gaia}-parallax radii via equation~(1) removes this luminous-giant radius bias\cite{Zinn2019,Pinsonneault2025,CaoPinsonneault2025}, and our Thin Disk comparison operates at matched radii ($25.6$ versus $26.8\,R_\odot$; 8/8 pairs with $|\Delta R|<3.5\,R_\odot$, $p=0.021$). Second, any residual metal-poor scaling overestimation\cite{Epstein2014} acts conservatively in the Thin Disk---where $\mathrm{C}_2$-CH stars are slightly more metal-poor than CN-Ba stars, meaning a metal-poor downward correction would widen the CH primary-mass deficit further---while reinforcing our cautious interpretation of the Halo contrast. Third, our primary masses via equation~(1) are independent of the evolutionary-state $\Delta\nu$ correction $f_{\Delta\nu}$, and 8 of 10 Thin Disk $\mathrm{C}_2$-CH giants (plus 19 of 25 CN-Ba giants) exceed $R_{\mathrm{IR}} = 15\,R_\odot$, well above the $10$--$12\,R_\odot$ red clump; meanwhile, all 22 TESS $\mathrm{C}_2$-CH binaries span orbital periods $P = 231$--$2,439$\,d (median $1,023$\,d), strictly outside the $P \lesssim 100$--$200$\,d tidal-activity regime where red-giant oscillations are suppressed\cite{Beck2026}. Fourth, to verify primary masses independently of surface $\numax$ physics, we computed high-resolution ($\Delta f = 0.015$--$0.025\,\mu\mathrm{Hz}$) PSDs on contiguous blocks ($\ge 24$\,d, resolution $\le 0.42\,\Delta\nu_{\mathrm{Stello}}$) and measured $\Delta\nu$ via Gaussian-windowed envelope autocorrelation\cite{MosserAppourchaux2009} combining the fundamental lag with $0.5\Delta\nu$ ($\ell=1$) and $2\Delta\nu$ comb coherence over $[0.68, 1.35]\,\Delta\nu_{\mathrm{Stello}}$\cite{Stello2009} ($\Delta\nu_{\mathrm{Stello}} = 0.263\,\numax^{0.772}$). Among resolved detections ($\mathrm{ACF\ SNR}\ge 2.5$), $\Delta\nu/\Delta\nu_{\mathrm{Stello}}$ yields identical medians across Hon et al. benchmarks ($N=33$, $0.953$), CN-Ba ($N=30$, $0.961$) and $\mathrm{C}_2$-CH ($N=11$, $0.957$; CH versus Ba $p=0.89$; Extended Data Fig.~\ref{fig:ed_dnu_orb}a). Calibrating the asymptotic offset\cite{Sharma2016} $f_{\Delta\nu} = 0.9533$ directly on Hon et al. yields pure interior mean-density masses $M_{1,\Delta\nu} = [\Delta\nu / (135.1\,f_{\Delta\nu})]^2 R_{\mathrm{IR}}^3$ that reproduce the Thin Disk primary-mass deficit ($0.941$ versus $1.504\,\msun$, $p=9.1\times 10^{-5}$; all resolved $0.894$ versus $1.333\,\msun$, $p=4.6\times 10^{-5}$; Extended Data Fig.~\ref{fig:ed_dnu_orb}b).

To avoid optical molecular-blanketing errors in stellar radii, $\teff$ and $R_{\mathrm{IR}}$ were computed from extinction-corrected 2MASS $(J-K_s)_0$ and $M_{K_s,0}$\cite{GonzalezHernandezBonifacio2009} calibrated onto the Hon et al. radius scale (scale factor $1.0443$ across 133 benchmarks; differential $\teff(J-K_s) - T_{\mathrm{eff,APOGEE}}$ offset between CH and Ba is only $+31$\,K, consistent with hydrostatic dust-free warm carbon-giant atmospheres at $\teff \approx 4,200$--$4,800$\,K\cite{Aringer2009}). Because $M_1 \propto \numax L \teff^{-7/2}$, erasing the Thin Disk mass deficit via $\teff$ alone would require a $+423$\,K overestimation of $\mathrm{C}_2$-CH temperatures relative to CN-Ba---more than an order of magnitude larger than the observed $+31$\,K offset (a $-2.4\%$ mass effect), while mean-molecular-weight shifts in $\numax$\cite{Viani2017} remain $<2\%$. Independently integrating full eight-band SEDs (\textit{Gaia} $G_{\mathrm{BP}}, G, G_{\mathrm{RP}}$, 2MASS $J, H, K_s$, WISE $W1, W2$ plus Rayleigh--Jeans/Wien tails) yields $L_{\mathrm{SED}}/L_{\mathrm{IR}} = 0.990$ for $\mathrm{C}_2$-CH versus $0.994$ for CN-Ba and identical mass contrasts (Thin Disk $M_{1,\mathrm{SED}} = 1.109$ versus $1.514\,\msun$, $p=1.6\times 10^{-4}$; $\mwd = 0.566$ versus $0.607\,\msun$, $p=0.24$; all 67 stars $M_{1,\mathrm{SED}} = 0.927$ versus $1.337\,\msun$, $p=1.1\times 10^{-4}$). Strict-tier filtering ($\Delta\ln\mathcal{L}\ge 14$, $\mathrm{HBR}\ge 1.0$; 17 CH versus 35 Ba) yields the exact same Thin+Thick Disk primary-mass drop ($1.025$ versus $1.428\,\msun$, $p=1.4\times 10^{-4}$) and identical white-dwarf masses ($0.586$ versus $0.595\,\msun$, $p=0.65$); comparing our 10 Thin Disk $\mathrm{C}_2$-CH stars against all 73 Thin Disk seismic CN-Ba stars (Hon et al. plus new detections) likewise confirms $p = 4.1\times 10^{-4}$.

\subsection*{Hierarchical maximum-likelihood deconvolution, Galactic orbits and wide tertiaries}
We modelled observed $\log_{10}\fastro$ under $\mwd \sim \mathcal{N}(\mu_{\mathrm{WD}}, \sigma_{\mathrm{WD}}^2)$ convolved with empirical $M_1$ pools and propagated astrometric/period measurement errors (400 draws, $0.005<\fastro/\msun<0.60$, $\varpi_{\mathrm{corr}}>0.05$\,mas, 120 star-resampling bootstraps). Both shared-prior baselines (oxygen-rich Hon et al. Disk pools + Halo $\mathcal{N}(0.85, 0.05^2)$) and our new class-specific seismic pools (directly measured $\mathrm{C}_2$-CH pools of $N=10, 5, 7$ versus combined Hon+new CN-Ba pools of $N=73, 28, 6$ in the Thin Disk, Thick Disk and Halo; scatter floor $0.005\,\msun$; 150 joint finite-pool plus star bootstrap replicates; plus Halo sensitivity checks excluding the blue-straggler outlier HE~1425$-$2052 and restricting to $v_{\mathrm{tot}}>220\,\mathrm{km\,s}^{-1}$, which yields $+0.044\pm 0.019\,\msun$ and preserves the $+41.7\%$ orbital jump at $p=7.7\times 10^{-5}$) are evaluated in \texttt{run\_na\_fortification\_audit.py} and summarized in Extended Data Table~\ref{tab:ed1}. To test lower initial donor mass against period-dependent binary AGB truncation without errors-in-variables attenuation, we fitted a two-dimensional Gauss--Hermite marginalized joint likelihood to $(\log_{10} M_{1,\mathrm{obs}}, \log_{10} \fastro)$ across all 131 Thin Disk (and 176 full Disk) unique seismic binaries, propagating each star's exact catalog $M_1$ uncertainty (Hon et al. $\sigma_{\numax}$, $\sigma_{R_\star}$, $\sigma_{\teff}$, median 15.1\%; direct TESS median 9.5\%) and astrometric/period $\log_{10}\fastro$ error under $\log_{10}\mwd \sim \mathcal{N}(\log_{10} M_{\mathrm{WD},1.4} + \beta_{M_1}\log_{10}(M_{1,\mathrm{true}}/1.4) + \beta_P\log_{10}(P/1000\,\mathrm{d}),\, \sigma_{\mathrm{WD}}^2)$ (Extended Data Fig.~\ref{fig:ed_eiv}). To test sensitivity to the 79 unconfirmed XP-only CH classifications, we performed a fixed-seed contamination stress test (500 realizations), randomly replacing 0--30\% of the 120 CH systems with Ba-like stars and recomputing the median $\fastro$ ratio and Mann--Whitney $p$ (Extended Data Table~\ref{tab:ed3}). We compared the full EIV model with $M_1$-only and period-only variants using AIC and BIC; the $M_1$-only model is preferred over the full model by $\Delta$BIC $\approx -4$, whereas the period-only model is strongly disfavoured. Three-dimensional Galactic orbits for all 587 non-LPV $\mathrm{C}_2$-CH and CN-Ba binaries were integrated for 1.5\,Gyr via symplectic leapfrog integration in an axisymmetric \texttt{MWPotential2014}-like Milky Way potential\cite{Bovy2015} (Miyamoto--Nagai disk, Hernquist bulge and NFW halo normalized to $V_c(8.12\,\mathrm{kpc}) = 229\,\mathrm{km\,s}^{-1}$), yielding $z_{\max}$, $e_{\mathrm{Gal}}$ and $L_z$ (Thick Disk $L_z = 1,423$ versus $1,920\,\mathrm{kpc\,km\,s}^{-1}$, $p=3.7\times 10^{-3}$; combined $z_{\max} = 1.319$ versus $0.576$\,kpc, $p=1.0\times 10^{-17}$; Halo $e_{\mathrm{Gal}} = 0.859$ versus $0.693$, $p=0.030$; \texttt{data/na\_galactic\_orbits\_587.csv}; Extended Data Fig.~\ref{fig:ed_dnu_orb}c). Co-eval wide-tertiary verification (79 \texttt{nss\_resolved\_pair} siblings), 1-to-1 six-dimensional covariate matching (115 balanced pairs), six-covariate OLS regressions (HC3 robust SE $0.016$\,dex in $\log_{10}\fastro$, $0.009$ in $e$), and separation/long-period checks ($a\ge 3.2$\,AU: $p_e=0.56$, $p_f=5.8\times 10^{-6}$; 6 within-population period-matched pairs at $P\ge 1,800$\,d: $p_f=0.844$) follow identical offline scripts.

\subsection*{Data availability}
Primary astrometric, orbital, variability, multiplicity and BP/RP data are publicly available from the ESA \textit{Gaia} DR4 archive (\url{https://gea.esac.esa.int/archive/}), TESS QLP light curves from MAST/AWS S3, Hon et al. asteroseismic data from VizieR (\texttt{J/ApJ/919/131/table1}), and external spectroscopy from SIMBAD, CGCS, LAMOST DR7, GALAH DR3/DR4 and APOGEE DR16/DR17. Frozen analysis tables---including the 3,101-star catalog (\texttt{Supplementary\_\allowbreak Data\_\allowbreak 1\_\allowbreak DR4\_\allowbreak 3101\_\allowbreak BaCH\_\allowbreak WD\_\allowbreak Master.csv/.parquet}), the 67-star direct TESS asteroseismic and interior-$\Delta\nu$ catalog (\texttt{na\_\allowbreak tess\_\allowbreak direct\_\allowbreak ch\_\allowbreak ba\_\allowbreak seismic.csv}), the 65-star Hon et al. blind calibration (\texttt{na\_\allowbreak tess\_\allowbreak hon\_\allowbreak blind\_\allowbreak calibration.csv}), the 587-star 3D Galactic orbit catalog (\texttt{na\_\allowbreak galactic\_\allowbreak orbits\_\allowbreak 587.csv}), the 120-star external carbon-purity and APOGEE C/O tables (\texttt{na\_\allowbreak ch120\_\allowbreak external\_\allowbreak purity\_\allowbreak and\_\allowbreak co.csv}, \texttt{na\_\allowbreak apogee\_\allowbreak co\_\allowbreak ch\_\allowbreak ba.csv}) and audit summaries (\texttt{na\_\allowbreak stats\_\allowbreak summary.json}, \texttt{na\_\allowbreak fortification\_\allowbreak audit.json}, \texttt{na\_\allowbreak tess\_\allowbreak null\_\allowbreak fpr\_\allowbreak audit.json})---are included in \texttt{data/}.

\subsection*{Code availability}
Offline Python scripts (\texttt{run\_\allowbreak na\_\allowbreak fortification\_\allowbreak audit.py}, \texttt{generate\_\allowbreak na\_\allowbreak figures.py} and \texttt{verify\_\allowbreak na\_\allowbreak results.py}) reproduce all statistical audits, hierarchical deconvolutions and publication figures deterministically from \texttt{data/}.

\subsection*{Acknowledgements}
This work made use of data from ESA \textit{Gaia} (\url{https://www.cosmos.esa.int/gaia}), NASA TESS (including MIT QLP), 2MASS, WISE, LAMOST, GALAH, SDSS/APOGEE and SIMBAD/VizieR.

\subsection*{Author contributions}
All authors contributed to data curation, spectral and orbital analysis, TESS asteroseismic calibration, theoretical interpretation and manuscript preparation.

\subsection*{Competing interests}
The authors declare no competing interests.

\bibliographystyle{unsrtnat}
\bibliography{na_refs}

\clearpage
\setcounter{topnumber}{2}
\renewcommand{\topfraction}{0.90}
\renewcommand{\textfraction}{0.08}
\normalsize\linespread{1.10}\selectfont
\section*{Extended Data}
\setcounter{figure}{0}
\renewcommand{\figurename}{Extended Data Fig.}
\renewcommand{\theHfigure}{ED.\arabic{figure}}
\setcounter{table}{0}
\renewcommand{\tablename}{Extended Data Table}
\renewcommand{\theHtable}{ED.\arabic{table}}

\begin{figure}[!ht]
\centering
\includegraphics[width=\textwidth]{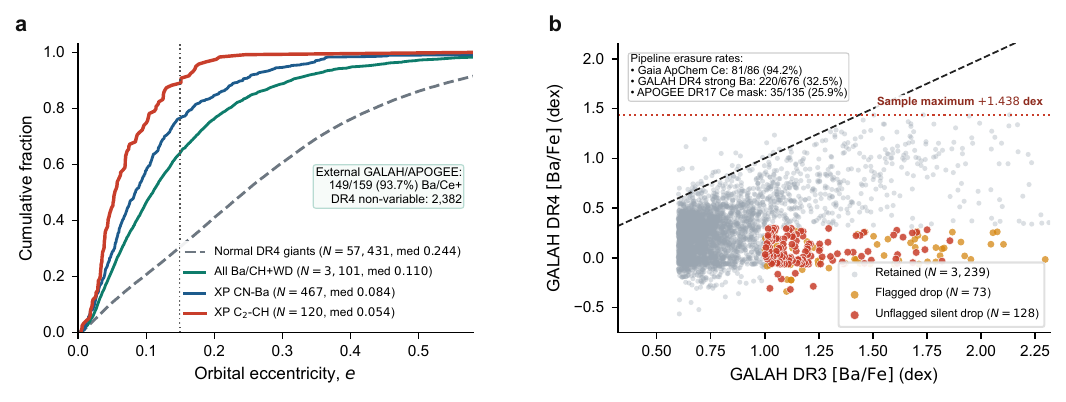}
\caption{\textbf{All-sky circularization baseline against 57,431 normal giant binaries and spectroscopic pipeline erasure.}
\textbf{a}, Cumulative orbital eccentricity distributions progressing from 57,431 chemically normal dark-companion cool giants in DR4 (dashed grey, median $e=0.244$) to our 3,101 reverse-blanketing Ba/CH+WD catalog (teal, $e=0.110$; 149/159 = 93.7\% externally Ba/Ce-confirmed), XP-confirmed CN-Ba giants ($N=467$, cobalt, $e=0.084$) and XP-confirmed $\mathrm{C}_2$-CH giants ($N=120$, vermilion, $e=0.054$).
\textbf{b}, Molecular-blanketing erasure across automated survey pipelines: GALAH DR3 versus DR4 $\mathrm{[Ba/Fe]}$ across 3,461 cool Ba giants reveals a sample ceiling at $+1.438$\,dex (zero stars $\ge +1.50$\,dex versus 193 in DR3) and 220/676 (32.5\%) strong-Ba collapses, comprising 128 unflagged silent drops (vermilion; 18.9\%), 73 flagged drops below $+0.30$\,dex (amber) and 19 missing DR4 Ba values; top-left box summarizes parallel erasure in \textit{Gaia} DR4 \texttt{ApChem} Ce (94.2\%) and APOGEE DR17 Ce (25.9\%).}
\label{fig:ed_erasure}
\end{figure}

\begin{figure}[!ht]
\centering
\includegraphics[width=\textwidth]{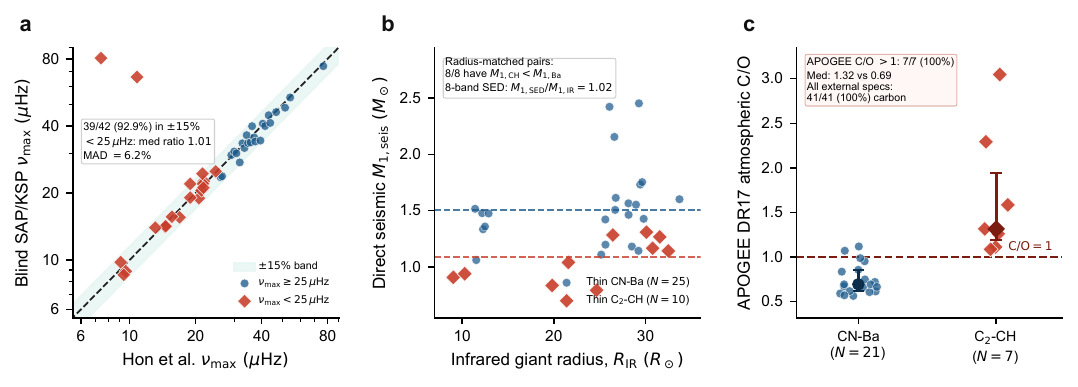}
\caption{\textbf{Blind low-frequency TESS calibration, radius-matched primary-mass check and external carbon-star confirmation.}
\textbf{a}, Blind validation of our multi-sector TESS QLP \texttt{SAP/KSPSAP} Kallinger et al.\cite{Kallinger2014} pipeline against 42 detected Hon et al.\cite{Hon2021} benchmarks across $6.9$--$76.5\,\mu\mathrm{Hz}$: 39/42 (92.9\%) lie within $\pm 15\%$ (shaded band; MAD $6.2\%$; median ratio $1.01$ below $25\,\mu\mathrm{Hz}$, vermilion diamonds; 0/200 false positives on pure-granulation null mocks).
\textbf{b}, Direct seismic primary mass $\mseis$ versus infrared giant radius $R_{\mathrm{IR}}$ for Thin Disk $\mathrm{C}_2$-CH ($N=10$, vermilion diamonds) and CN-Ba ($N=25$, cobalt circles); dashed lines mark medians ($1.09$ versus $1.51\,\msun$, $p=1.4\times 10^{-4}$). Eight of eight strict 1-to-1 radius-matched pairs ($|\Delta R|<3.5\,R_\odot$) show $M_{1,\mathrm{CH}} < M_{1,\mathrm{Ba}}$, and full eight-band SED radii confirm $M_{1,\mathrm{SED}}/M_{1,\mathrm{IR}}=1.02$ for both classes.
\textbf{c}, Direct APOGEE DR17 atmospheric C/O ratios for non-LPV \texttt{AstroSpectroSB1} $\mathrm{C}_2$-CH ($N=7$: 7/7 have $\mathrm{C/O}>1$, median 1.32, range 1.09--3.05) versus CN-Ba ($N=21$, median 0.69; $p=1.1\times 10^{-4}$). Across SIMBAD, CGCS, LAMOST DR7 and APOGEE DR17 combined, all 41 independently classified stars among our 120 non-LPV $\mathrm{C}_2$-CH giants are confirmed carbon stars (41/41 = 100.0\% purity).}
\label{fig:ed_tess_cal}
\end{figure}

\clearpage
\begin{figure}[!ht]
\centering
\includegraphics[width=\textwidth]{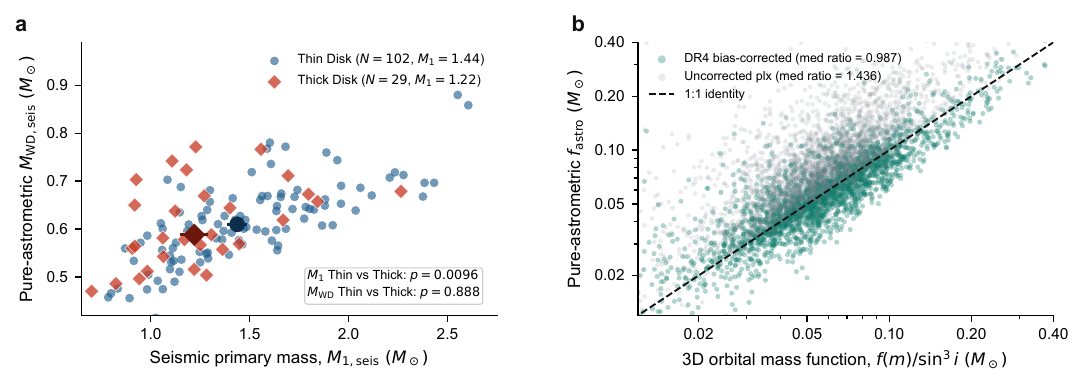}
\caption{\textbf{Galactic disk primary-mass gradient in Hon et al. and DR4 parallax bias validation.}
\textbf{a}, Pure-astrometric $\mwdseis$ versus $\mseis$ for Thin Disk ($N=102$, cobalt circles) and Thick Disk ($N=29$, vermilion diamonds) \texttt{Flag} $=1$ Ba/CH+WD binaries from Hon et al.\cite{Hon2021}. Thick Disk primaries are less massive ($1.22$ versus $1.44\,\msun$, $p = 0.0096$) while their white-dwarf companions show no significant shift ($p = 0.888$).
\textbf{b}, Pure-astrometric $\fastro$ versus three-dimensional $f(m)/\sin^3 i$ across all 2,627 \texttt{AstroSpectroSB1} catalog binaries before (grey, median ratio $1.436$) and after (teal, median ratio $0.987$) applying each star's DR4 \texttt{tentative\_parallax\_bias}\cite{Lindegren2026}.}
\label{fig:ed_astro_diag}
\end{figure}

\begin{figure}[!ht]
\centering
\includegraphics[width=\textwidth]{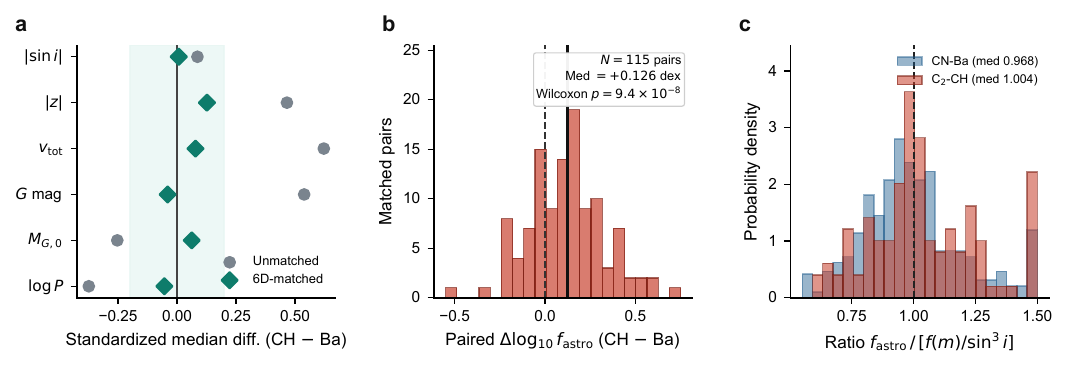}
\caption{\textbf{Six-dimensional covariate matching, paired mass-function excess and luminous-dilution audit.}
\textbf{a}, Standardized median differences ($\mathrm{C}_2$-CH minus CN-Ba) across six blanketing-free kinematic, photometric and orbital covariates before (grey circles) and after (teal diamonds) 1-to-1 within-population matching ($N=115$ pairs; all post-match covariates balanced with Mann--Whitney $p = 0.46$--$0.91$).
\textbf{b}, Distribution of paired pure-astrometric mass-function differences $\Delta\log_{10}\fastro$ across the 115 matched pairs (median $+0.126$\,dex, two-sided Wilcoxon $p = 9.4\times 10^{-8}$).
\textbf{c}, Distribution of the ratio $\fastro / [f(m)/\sin^3 i]$ for CN-Ba (median $0.968$) and $\mathrm{C}_2$-CH (median $1.004$), directly bounding differential chromatic DR4 parallax offsets to $+0.0054$\,mas (95\% CI $[+0.0014, +0.0101]$\,mas).}
\label{fig:ed_6d}
\end{figure}

\clearpage
\begin{figure}[!ht]
\centering
\includegraphics[width=\textwidth]{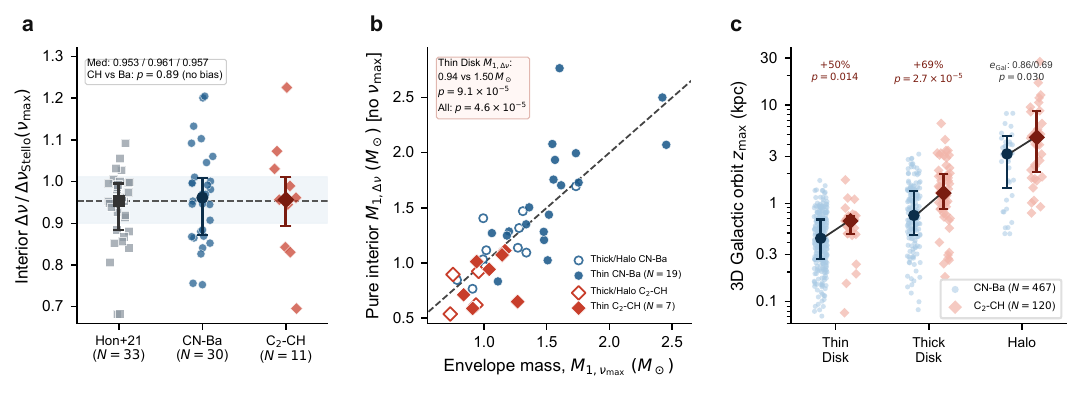}
\caption{\textbf{Direct interior large frequency separation and three-dimensional Milky Way orbital actions.}
\textbf{a}, Envelope-autocorrelation\cite{MosserAppourchaux2009} large frequency separation normalized to the canonical red-giant scaling\cite{Stello2009}, $\Delta\nu / \Delta\nu_{\mathrm{Stello}}(\numax)$, across resolved multi-sector Hon et al. benchmarks ($N=33$, median $0.953$), CN-Ba ($N=30$, $0.961$) and $\mathrm{C}_2$-CH giants ($N=11$, $0.957$; CH versus Ba Mann--Whitney $p=0.89$), ruling out carbon-star atmospheric-opacity bias in $\numax$.
\textbf{b}, Pure interior mean-density mass $M_{1,\Delta\nu} \propto (\Delta\nu/f_{\Delta\nu})^2 R_{\mathrm{IR}}^3$ (calibrated on Hon et al.\cite{Sharma2016}, with zero $\numax$ input) versus $M_{1,\numax}$ across all 41 resolved systems. Pure interior masses independently confirm the Thin Disk primary-mass deficit ($0.94$ versus $1.50\,\msun$, $p=9.1\times 10^{-5}$; all resolved $0.89$ versus $1.33\,\msun$, $p=4.6\times 10^{-5}$).
\textbf{c}, Maximum vertical Galactic excursion $z_{\max}$ from three-dimensional leapfrog orbital integrations\cite{Bovy2015} across all 587 non-LPV DR4 binaries ($120$ $\mathrm{C}_2$-CH versus $467$ CN-Ba). $\mathrm{C}_2$-CH binaries exhibit $+50\%$ higher $z_{\max}$ even within the Thin Disk ($0.661$ versus $0.441$\,kpc, $p=0.014$), $+69\%$ higher in the Thick Disk ($1.271$ versus $0.754$\,kpc, $p=2.7\times 10^{-5}$) and higher orbital eccentricities in the Halo ($e_{\mathrm{Gal}}=0.859$ versus $0.693$, $p=0.030$), independently verifying older stellar ages.}
\label{fig:ed_dnu_orb}
\end{figure}

\begin{figure}[!ht]
\centering
\includegraphics[width=\textwidth]{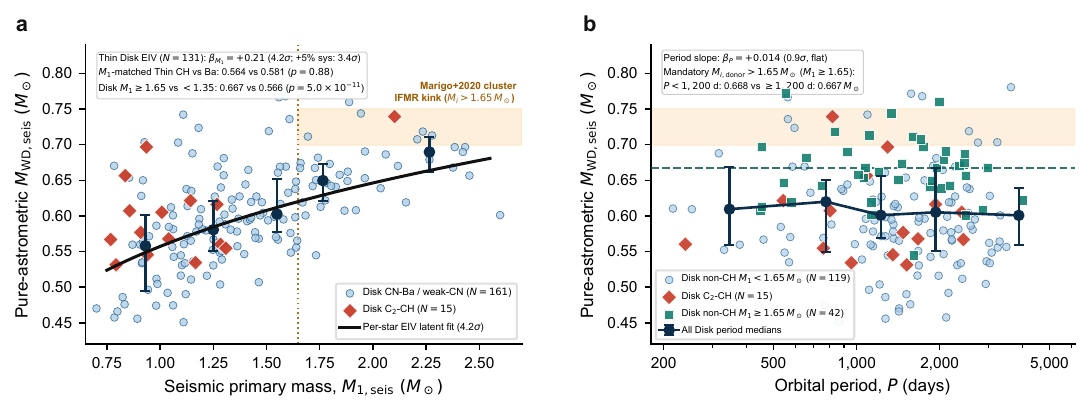}
\caption{\textbf{Quantitative separation of lower initial donor mass from moderate binary AGB truncation in 176 Disk seismic binaries.}
\textbf{a}, Pure-astrometric $\mwdseis$ versus $\mseis$ across all 176 unique Disk seismic Ba/CH+WD binaries (15 Disk $\mathrm{C}_2$-CH vermilion diamonds; 161 Disk CN-Ba and weak-CN cobalt circles; dark circles show binned medians and interquartile ranges). The solid black curve shows the exact per-star errors-in-variables latent-$M_1$ joint likelihood fit across the 131 Thin Disk systems ($\beta_{M_1}=+0.214$, $4.2\sigma$; $3.4\sigma$ with an extra 5\% systematic $M_1$ floor): $\mwd$ rises from $0.557\,\msun$ at $M_1=1.0\,\msun$ to $0.646\,\msun$ at $2.0\,\msun$. At matched primary mass ($M_1 \in [0.75, 1.35]\,\msun$), Thin Disk $\mathrm{C}_2$-CH ($0.564\,\msun$) matches CN-Ba ($0.581\,\msun$, $p=0.88$), whereas mandatory $M_{i,\mathrm{donor}}>1.65\,\msun$ non-CH Disk binaries ($M_1 \ge 1.65\,\msun$, $N=42$) rise to $0.667\,\msun$ ($p=5.0\times 10^{-11}$ versus $M_1<1.35\,\msun$), remaining $0.033$--$0.083\,\msun$ below the amber open-cluster kink\cite{Marigo2020}.
\textbf{b}, Orbital period invariance of $\mwdseis$ across $P=200$--$6,000$\,d ($a=1.5$--$4.9$\,AU; $\beta_P=+0.014$, $0.9\sigma$). Both the full Disk binned track (navy circles) and the mandatory $M_{i,\mathrm{donor}}>1.65\,\msun$ non-CH subsample ($N=42$, teal squares: $0.668$ versus $0.667\,\msun$ below and above $1,200$\,d) show zero period gradient, demonstrating that lower initial donor mass drives the dominant $\mwd$ scaling while any binary AGB truncation operates moderately across the interacting period range.}
\label{fig:ed_eiv}
\end{figure}

\clearpage
\begin{figure}[!ht]
\centering
\includegraphics[width=\textwidth]{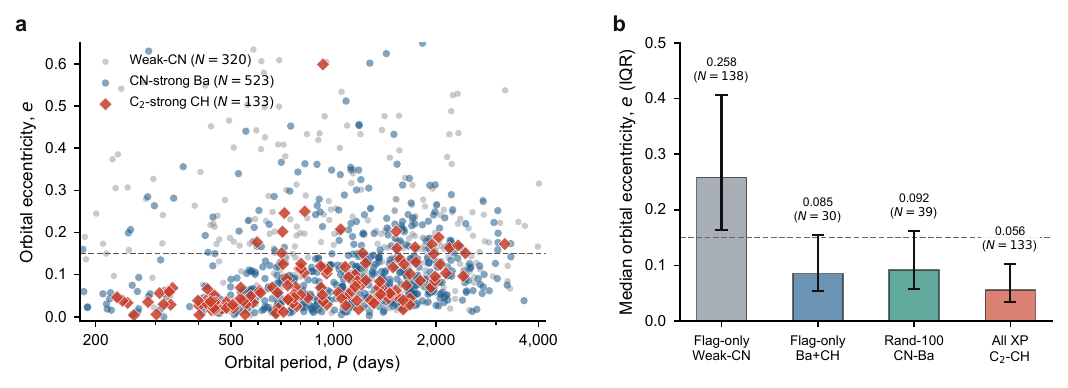}
\caption{\textbf{Orbital period--eccentricity architecture and selection-cohort decomposition.}
\textbf{a}, Orbital eccentricity $e$ versus period $P$ across all 976 non-LPV calibrated DR4 XP catalog binaries (weak-CN grey, CN-strong Ba cobalt, $\mathrm{C}_2$-strong CH vermilion diamonds; dashed line at $e=0.15$).
\textbf{b}, Median eccentricity and interquartile range demonstrating clean XP separation of the 168 flag-only boundary giants into 138 weak-CN eccentric interlopers ($e=0.258$) versus 30 true circular Ba/CH binaries ($e=0.085$), alongside the unbiased 100-star random catalog draw (39 CN-Ba at $e=0.092$, zero $\mathrm{C}_2$-CH) and all 133 non-LPV $\mathrm{C}_2$-CH binaries (120 \texttt{AstroSpectroSB1}; $e=0.056$).}
\label{fig:ed_pe_arch}
\end{figure}

\begin{table}[!ht]
\centering
\caption{\textbf{Population-stratified \textit{Gaia} DR4 orbits, direct TESS asteroseismology and hierarchical white-dwarf masses.}}
\label{tab:ed1}
\sffamily\footnotesize
\renewcommand{\arraystretch}{1.16}
\resizebox{\textwidth}{!}{%
\begin{tabular}{lccccccc}
\toprule
Population & $N_{\mathrm{CH}} / N_{\mathrm{Ba}}$ & Median $e$ & $\fastro$ ($\msun$) & Direct TESS $M_{1,\mathrm{seis}}$ & Direct TESS $\mwdseis$ & Shared-$M_1$ ML $\mu_{\mathrm{WD}}$ & Seismic-$M_1$ ML $\mu_{\mathrm{WD}}$ \\
 & (DR4 / TESS) & CH / Ba ($p$) & CH / Ba ($p$) & CH / Ba ($p$) & CH / Ba ($p$) & CH / Ba ($\Delta$) & CH / Ba ($\Delta$ [95\% CI]) \\
\midrule
\rowcolor{nahighlight}\textbf{Thin Disk} & \textbf{28 / 271} & \textbf{0.042 / 0.077} & \textbf{0.0725 / 0.0515} & \textbf{1.092 / 1.507} & \textbf{0.564 / 0.594} & \textbf{$0.718 / 0.600$} & \textbf{$0.588 / 0.595$} \\
\rowcolor{nahighlight} & (10 / 25) & ($5.6\times 10^{-4}$) & ($8.1\times 10^{-6}$) & ($1.4\times 10^{-4}$) & ($0.22$) & ($+0.118\pm 0.025$) & ($-0.007$ [$-0.080, +0.052$]) \\
Thick Disk & 56 / 157 & 0.058 / 0.089 & 0.0867 / 0.0600 & 0.936 / 1.199 & 0.607 / 0.608 & $0.674 / 0.600$ & $0.571 / 0.566$ \\
 & (5 / 14) & ($2.1\times 10^{-2}$) & ($2.6\times 10^{-6}$) & ($0.39$) & ($0.34$) & ($+0.074\pm 0.017$) & ($+0.004$ [$-0.055, +0.080$]) \\
Galactic Halo & 36 / 39 & 0.057 / 0.115 & 0.0972 / 0.0708 & 0.799 / 0.951 & 0.651 / 0.560 & $0.602 / 0.520$ & $0.599 / 0.549$ \\
 & (7 / 6) & ($7.9\times 10^{-3}$) & ($1.7\times 10^{-5}$) & ($0.10$) & ($0.073$) & ($+0.082\pm 0.017$) & ($+0.049$ [$-0.004, +0.114$]) \\
\midrule
\rowcolor{nahighlight}\textbf{Combined} & \textbf{120 / 467} & \textbf{0.054 / 0.084} & \textbf{0.0855 / 0.0553} & \textbf{0.938 / 1.336} & \textbf{0.598 / 0.594} & --- & --- \\
\rowcolor{nahighlight} & (22 / 45) & ($3.5\times 10^{-5}$) & ($2.5\times 10^{-22}$) & ($1.3\times 10^{-4}$) & ($0.58$) & --- & --- \\
\bottomrule
\end{tabular}}
\end{table}

\clearpage
\begin{table}[!ht]
\centering
\caption{\textbf{Systematic-error audits, external spectroscopic purity and asteroseismic robustness checks.}}
\label{tab:ed2}
\sffamily\footnotesize
\renewcommand{\arraystretch}{1.18}
\setlength{\tabcolsep}{4pt}
\begin{tabular}{>{\raggedright\arraybackslash}p{3.5cm}>{\raggedright\arraybackslash}p{2.6cm}>{\raggedright\arraybackslash}p{5.9cm}>{\raggedright\arraybackslash}p{3.3cm}}
\toprule
Audit / Test & Sample & Key quantitative result & Conclusion \\
\midrule
1. External carbon purity \& C/O & 120 CH (41 cls) / 28 AP17 & 41/41 (100\%) carbon (SIMBAD 32/32, LAMOST 9/9); APOGEE C/O $>1$: 7/7 (med 1.32 vs Ba 0.69, $p=1.1\times 10^{-4}$) & Verified $\mathrm{C/O}>1$ CH purity \\
\rowcolor{nahighlight}2. Pure astrometry vs 3D orbit & 120 CH vs 467 Ba & $\fastro$ $+54.5\%$ ($p=2.5\times 10^{-22}$); $f_{\mathrm{3D}}$ $+50.4\%$ ($p=8.4\times 10^{-16}$); all 3 pops $p<6\times 10^{-4}$ & Not $(1-e^2)^{3/2}$ or RV bias \\
3. Direct chromatic parallax bound & 120 CH vs 467 Ba & $\Delta\varpi(\mathrm{CH}-\mathrm{Ba}) = +0.0054$\,mas [95\% CI $+0.0014, +0.0101$]; Disk $\le +0.015$ vs $+0.046$--$0.057$ needed & Rules out parallax-bias artefact \\
\rowcolor{nahighlight}4. Ultra-clean \& 6D-matched pairs & 91 vs 334 / 115 pairs & Ultra-clean $p_{\mathrm{astro}}=3.4\times 10^{-18}$; 6D pairs $p_e=9.8\times 10^{-5}$, $p_{\mathrm{astro}}=9.4\times 10^{-8}$; OLS $t=+8.12$ & Robust to covariates/SNR/GOF \\
5. Blind TESS $\numax$ \& null FPR & 42/65 Hon+21 / 200 mocks & 39/42 (92.9\%) in $\pm 15\%$ (MAD 6.2\%, $<25\,\mu$Hz ratio $1.01$); 0/200 (0.0\%) pure-granulation FPR (max null $\Delta\ln\mathcal{L}=2.13$) & Zero low-frequency or noise bias \\
\rowcolor{nahighlight}6. Direct TESS CH vs Ba masses & 22 CH vs 45 Ba (3 pops) & Thin Disk $M_1 = 1.09$ vs $1.51\,\msun$ ($p=1.4\times 10^{-4}$); 8/8 radius-matched; Disk $\mwd = 0.58$ vs $0.60\,\msun$ ($p=0.69$); Halo $0.65$ vs $0.56$ & $M_1$ selection drives Disk jump \\
7. Direct interior $\Delta\nu$ (no $\numax$) & 11 CH / 30 Ba / 33 Hon & $\Delta\nu/\Delta\nu_{\mathrm{Stello}} = 0.957$ (CH) vs $0.961$ (Ba) vs $0.953$ (Hon), $p=0.89$; Thin Disk $M_{1,\Delta\nu} = 0.94$ vs $1.50\,\msun$ ($p=9.1\times 10^{-5}$) & Rules out C-star $\numax$ opacity bias \\
\rowcolor{nahighlight}8. 8-band SED \& ext.-confirmed CH & 67 TESS / 11 ext. CH & $M_{1,\mathrm{SED}}/M_{1,\mathrm{IR}}=1.020$ vs $1.018$; ext.-confirmed Thin CH $M_1=0.925$ vs $1.507\,\msun$ ($p=1.2\times 10^{-4}$), $\mwd=0.597$ vs $0.594$ & Zero $R_{\mathrm{IR}}$ blanketing bias \\
9. 3D Galactic orbits ($z_{\max}, e_{\mathrm{Gal}}$) & All 587 DR4 binaries & Thin Disk $z_{\max} = 0.661$ vs $0.441$\,kpc ($p=0.014$); Thick $1.271$ vs $0.754$\,kpc ($p=2.7\times 10^{-5}$); Halo $e_{\mathrm{Gal}} = 0.859$ vs $0.693$ ($p=0.030$) & Independent kinematic-age proof \\
\rowcolor{nahighlight}10. Donor mass vs truncation EIV & 131 Thin / 176 Disk & Per-star EIV $\beta_{M_1}=+0.214$ ($4.2\sigma$; $+5\%$ sys: $3.4\sigma$), $\beta_P=+0.014$ ($0.9\sigma$); $M_1$-matched Thin CH/Ba $0.564$/$0.581$ ($p=0.88$); $M_1\ge 1.65$ $0.667\,\msun$ ($p=5.0\times 10^{-11}$) & Lower $M_{i,\mathrm{donor}}$ primary; modest truncation \\
11. Pure Halo \& mixed TESS & $v>220$ / 190 unique & Pure Halo $v>220$: $+41.7\%$ ($p=7.7\times 10^{-5}$), excl. BS $+0.027\pm 0.018$; Hon $e$--$\mwd$ $p=1.2\times 10^{-3}$, merged 190: $p=0.028$ & Halo hint transparent; $e$ tracks $\mwd$ \\
\bottomrule
\end{tabular}
\end{table}

\begin{table}[!ht]
\centering
\caption{\textbf{Contamination stress test and errors-in-variables model comparison.}}
\label{tab:ed3}
\sffamily\footnotesize
\renewcommand{\arraystretch}{1.18}
\setlength{\tabcolsep}{6pt}
\begin{tabular}{lcccc}
\toprule
\textbf{a. CH contamination stress test} & Median $\fastro$ ratio & 95\% interval & Median $p$ & Fraction $p<0.05$ \\
\midrule
0\% (nominal) & 1.545 & [1.545, 1.545] & $2.5\times10^{-22}$ & 1.00 \\
10\% & 1.506 & [1.477, 1.542] & $3.2\times10^{-18}$ & 1.00 \\
20\% & 1.460 & [1.392, 1.514] & $7.6\times10^{-15}$ & 1.00 \\
\rowcolor{nahighlight}\textbf{30\%} & \textbf{1.392} & \textbf{[1.326, 1.476]} & \textbf{$1.4\times10^{-11}$} & \textbf{1.00} \\
\bottomrule
\end{tabular}

\vspace{7pt}
\begin{tabular}{lcccc}
\toprule
\textbf{b. EIV model} & $\Delta$AIC (Thin) & $\Delta$BIC (Thin) & $\Delta$AIC (Disk) & $\Delta$BIC (Disk) \\
\midrule
\rowcolor{nahighlight}\textbf{$M_1$-only} & \textbf{$-1.14$} & \textbf{$-4.01$} & \textbf{$-1.20$} & \textbf{$-4.37$} \\
Period-only & $+15.51$ & $+12.63$ & $+5.85$ & $+2.68$ \\
\bottomrule
\end{tabular}
\par\smallskip
{\raggedright\sffamily\footnotesize\color{naslate}
Panel \textbf{a} replaces the stated fraction of the 120 CH systems with random Ba-like stars (500 fixed-seed realizations). Panel \textbf{b} reports information criteria relative to the full model; negative values indicate a better model. The $M_1$-only model is preferred over the full model, whereas the period-only model is strongly disfavoured. The full model's period slope is $+0.014$ ($0.9\sigma$).}
\end{table}

\end{document}